\documentclass[twocolumn,trackchanges]{aastex701}

\usepackage{amsmath}

\begin{document}

\title{CLS-Gaia. II. Mutual Inclinations of Giant Planets}

\author[0000-0002-9305-5101]{Luke B. Handley}
\altaffiliation{NSF Graduate Research Fellow}
\affiliation{Department of Astronomy, California Institute of Technology, Pasadena, CA 91125, USA}
\email[show]{lhandley@caltech.edu}  

\author[0000-0001-8638-0320]{Andrew W. Howard}
\affiliation{Department of Astronomy, California Institute of Technology, Pasadena, CA 91125, USA}
\email{ahoward@caltech.edu}

\author[0000-0002-1838-4757]{Aniket Sanghi}
\altaffiliation{NSF Graduate Research Fellow}
\affiliation{Department of Astronomy, California Institute of Technology, Pasadena, CA 91125, USA}
\email{asanghi@caltech.edu}

\author[0000-0002-8895-4735]{Dimitri Mawet}
\affiliation{Department of Astronomy, California Institute of Technology, Pasadena, CA 91125, USA}
\affiliation{Jet Propulsion Laboratory, California Institute of Technology, Pasadena, CA 91109, USA}
\email{dmawet@astro.caltech.edu}

\author[0000-0002-3725-3058]{Lauren M.\ Weiss}
\affiliation{Department of Physics and Astronomy, University of Notre Dame, Notre Dame, IN 46556, USA}
\email{lweiss4@nd.edu}

\author[0000-0003-0967-2893]{Erik A.\ Petigura}
\affiliation{Department of Physics \& Astronomy, University of California Los Angeles, Los Angeles, CA 90095, USA}
\email{petigura@astro.ucla.edu}

\author[0000-0003-3504-5316]{Benjamin J.\ Fulton}
\affiliation{NASA Exoplanet Science Institute / Caltech-IPAC, Pasadena, CA 91125, USA}
\email{bjfulton@ipac.caltech.edu}

\author[0000-0002-0531-1073]{Howard Isaacson} 
\affiliation{{Department of Astronomy,  University of California Berkeley, Berkeley CA 94720, USA}}
\email{hisaacson@berkeley.edu}

\author[0000-0002-8965-3969]{Steven Giacalone}
\affiliation{NASA Exoplanet Science Institute / Caltech-IPAC, Pasadena, CA 91125, USA}
\email{giacalone@astro.caltech.edu}

\author[0009-0005-0100-7612]{Jack Foley}
\affiliation{Department of Physics \& Astronomy, University of California Los Angeles, Los Angeles, CA 90095, USA}
\email{jackfoley1929@g.ucla.edu}

\begin{abstract}

Along with the masses, eccentricities, and orbital spacings of extrasolar planets, mutual inclinations between orbits are key architectural features of planetary systems. 
They encode the exchange of angular momentum between stars, disks, and planets, constraining dynamics such as long-range migration, planet-planet scattering, and secular interactions.  
To date, mutual inclinations between giant planets in au-scale orbits have not been measured at the population level.
As described in Paper I of this series, simultaneous fitting of radial velocities (RVs) and epoch astrometry breaks degeneracies in companion masses, orbital inclinations, and longitudes of ascending nodes, facilitating direct measurement of mutual inclinations.  
In this work, we applied the technique to Gaia-DR4 astrometry and RVs from the California Legacy Survey (CLS) --- a touchstone sample of bright stars and well-characterized planets studied over several decades.
We measured the three-dimensional orbital architectures of 14 planetary systems and find that 13 of 16 giant-planet pairs have mutual inclinations that are consistent with flat, aligned architectures at $3\sigma$.
We used these measurements to assess the evidence for several population models of the mutual inclinations in planetary systems. 
A mixture of two Rayleigh distributions is preferred, with flat architectures with $\sim$2$^\circ$ dispersion in mutual inclination for roughly three quarters ($0.71^{+0.16}_{-0.18}$) of these systems, while the remainder have misalignments of ${\sim}20^\circ$. 
This result suggests that most systems of multiple giant planets evolved quiescently enough to preserve their primordial coplanarity, comparable to that of Jupiter and Saturn.
\end{abstract}


\section{Introduction}

The evolution of planetary systems unfolds over millions to billions of years. To understand the formational processes at work, present-day planetary systems must be inverted into their initial conditions preceding dynamical evolution. This problem is difficult given that most observations take place after many of the relevant dynamical timescales. While planetary demographics (masses, spacings, multiplicities, and eccentricities) provide important constraints on these processes, orbital orientations offer additional information that is largely inaccessible from demographics alone.

The dynamics of the orbits of giant planets (\(m\gtrsim0.3\,M_{\rm J}\)) are particularly consequential, given their dominant gravitational influence --- such is the role of Jupiter within our own Solar System (e.g., \citealt{Walsh2011,Batygin2015,Kruijer2017}). One outstanding question is the origin of `hot' and `warm' Jupiters in extrasolar systems, observed on short-period orbits, for which high-eccentricity migration (HEM) is a well-studied pathway (see \citealt{Dawson2018} and \citealt{Fabrycky2007}). In this context, planet-planet scattering is often invoked as a precursor mechanism by which orbital angular momentum is redistributed by close encounters between giant planets \citep{Chatterjee2008,Juric2008}, producing highly eccentric orbits directly amenable to tidal circularization \citep{Beauge2012}, and/or mutually inclined configurations that facilitate eccentricity excitation through von Zeipel--Kozai--Lidov (ZKL) effects \citep{Nagasawa2008,Naoz2011,Naoz2016}.

If the giant planets observed at short periods today  formed at wider separations, random scattering limits our ability to reconstruct the progenitor population. Instead, one may ask whether the present-day architectures of giant planet systems retain signatures consistent with scattering, with `hot' orbits being the dynamical extreme, given that the occurrence of giants at short separations is lower than at wide separations by about an order of magnitude \citep{Wittenmyer2020,Wright2012,Fulton2021}. Previous investigations have primarily approached this question through orbital eccentricities of giant planets, finding qualitative compatibility with a thermalizing process such as scattering \citep{Esposito2026,Dong2026,Morgan2026,Juric2008}. However, the eccentricities of short-period giants are also consistent with other mechanisms, for example, secular perturbations by distant giant planets that induce coplanar HEM (CHEM;  \citealt{Zink2023,Petrovich2016,Petrovich2015}). Mutual inclinations between planets offer a complementary probe of these mechanisms.

In this work, we combine decades of radial velocity (RV) observations from the California Legacy Survey (CLS) with the fourth data release from Gaia (DR4) epoch astrometry as part of the CLS-Gaia project \citep{Handley2026c}. CLS monitored 719 nearby, sun-like stars with Keck/HIRES and the Lick Hamilton and Levy spectrographs from 1987 to 2020 \citep{Rosenthal2021}. Targets were selected without prior knowledge of whether they host planets, and every star had to meet minimum requirements on the number of RVs and the observing baseline. The CLS RVs were searched with a single published pipeline, which yielded 178 planets and robust demographic results on giant-planet occurrence, including their relationships with inner small planets, and with one another \citep{Rosenthal2021,Rosenthal2022,Rosenthal2024}. 

However, RVs alone measure only minimum masses ($m\sin i_\text{orb}$) and projected orbits. Gaia DR4 astrometry (\citealt{Prusti2016,Brown2016,Brown2018,Vallenari2023}, GaiaCollaboration et al. 2026, A\&A, accepted) is sensitive to companions at $\sim$0.5--3~au \citep{Perryman2014,Lammers2026}, and modeling it together with the CLS RVs recovers full three-dimensional orbits and true masses.  Combining CLS-quality RVs with Gaia epoch astrometry also improves the sensitivity to lower-mass planets than searches of astrometry alone. Making use of this technique, we constrained the mutual inclinations in CLS systems hosting multiple giant planets and explored their relationship to processes such as planet-planet scattering. Our sample is drawn from a homogeneous set of stars and instruments and modeled with consistent methodology, so an ensemble analysis is well-warranted.


The remainder of this paper is organized as follows.  Section \ref{sec:mutual_ang_momenta} provides a review of previous measurements of angular momentum (mis)alignments of the orbits and spins in planetary systems.  Section \ref{sec:data} provides a description of the CLS-Gaia dataset. Sections \ref{sec:methods} and \ref{sec:results} summarize our fitting methods and measurements of mutual inclinations, respectively. Section \ref{sec:hierarchical} describes our modeling of the ensemble of mutual inclination measurements and Section \ref{sec:discussion} discusses the results in a broader context.

\section{Mutual Angular Momenta in Planetary Systems} \label{sec:mutual_ang_momenta}

The total angular momentum of a planetary system is distributed between the orbits and spins of its constituent bodies. The development of misalignments between angular momentum vectors may indicate strong interactions between these stars, planets, moons, and protoplanetary disks. The observational search for angular momentum misalignments is nearly as old as the field of extrasolar planets itself (e.g., \citealt{Queloz2000,Bundy2000,Winn2005}).  We summarize here the key measurements.

\subsection{Stellar obliquities} \label{sec:stellar_obliquity}

The angle between a star's rotational angular momentum (spin) and the orbital angular momentum of an orbiting planet is referred to as stellar obliquity, and is among the most studied angular momentum difference in the exoplanet literature \citep{Albrecht2022}. Stellar obliquities are well-described by a mixture model of two distinct populations of coplanar and isotropically misaligned (the full spectrum of angles, including fully retrograde) systems \citep{Knudstrup2024,Siegel2023,Campante2016,Winn2009,Fabrycky2009}. They have been further observed to depend on a multitude of properties: stellar effective temperature \citep{Winn2010,Wang2026a}, planetary mass \citep{Wang2026b,EspinozaRetamal2024,Bourrier2025}, orbital separation \citep{Wang2024,EspinozaRetamal2025,Wang2026c}, and planet multiplicity \citep{Radzom2024,Polanski2025,Handley2026}. 

High misalignment rates at short separations are alluring when viewed under the lens of HEM, as planets with sufficiently close periastron passages are expected to circularize into misaligned orbits. In this spirit, for many cases regarding hierarchical systems (transiting planets accompanied by distant, massive giant planets), the stellar obliquity of the inner transiting planet has been used as a proxy for inclination from the initial reference plane, and thus evidence for mutual inclination between the planets, e.g., WASP-107 \citep{Rubenzahl2021,Piaulet2021}, HAT-P-11 \citep{Yee2018}, and $\pi$ Men \citep{Xuan2020}.

\subsection{Star--disk alignments}

Misalignments between stellar spin and protoplanetary disks established during the primordial epoch (ages $\lesssim$10\,Myr) could
confound the star--planet obliquities of Section~\ref{sec:stellar_obliquity} by inducing star--planet misalignments without dynamical excitation \citep{Spalding2014}. Although alignment of the star--disk system is the historically favored `Nebular Hypothesis' \citep{Kant1755,Laplace1796}, the observational samples of \cite{Davies2019} and \citet{Biddle2025} challenge this. In those samples, roughly a third of nascent star-disk systems exhibit evidence for misalignments of $\sim$$20^\circ$--$30^\circ$ or more. Mature debris-disk systems demonstrate similar misalignments with their hosts \citep{Hurt2023}. 

Origins of the star-disk misalignment may range from chaotic onset of accretion onto the protostar \citep{Bate2010,Fielding2015}, to direct perturbations from companion stars \citep{Batygin2012}. Because planets are overwhelmingly aligned with their debris disks \citep{Zhang2026b}, and star--disk misalignments are comparable to star--planet obliquities in both frequency and magnitude \citep{Biddle2026}, some star--planet misalignments may be primordial rather than
products of HEM.

\subsection{Planet obliquities} \label{sec:planetary_obliquity}

In rare cases, exoplanetary rotational angular momenta can also be constrained and compared with the planet's orbital plane, otherwise known as planetary obliquity. At wide separations, giant planets appear to have isotropic planetary obliquities \citep{Poon2024,Poon2025}, whereas those at shorter separations (e.g., warm Jupiters) show consistency with systemic alignment at the population level given non-detections of oblateness-induced transit anomalies \citep{Lammers2026b}, although robust \textit{detections} of their planetary obliquities remain elusive. Even the strongest upper limits on close-in giant planetary obliquities are complicated to interpret given the strong modeling degeneracies (e.g., \citealt{Carter2010}).

Taken at face value, these observations suggest that angular momentum misalignment depends on separation, but likely for reasons distinct from those in Section~\ref{sec:stellar_obliquity}. The misaligned planets of \citet{Poon2025} are detectable by direct imaging and are therefore exceptionally massive and distant (many tens of au). Directly imaged companions also frequently exhibit high stellar obliquities \citep{Bowler2023}, plausibly reflecting formation by gravitational instability rather than core accretion. In contrast, warm Jupiters have low stellar obliquities \citep{Wang2024,EspinozaRetamal2025}, suggesting that the two populations are unrelated. The high planetary obliquities at wide separations therefore need not conflict with HEM or with the transition from misaligned hot Jupiters to aligned warm Jupiters. Indeed, high planetary obliquity is observed concurrently with low stellar obliquity \citep{Bryan2020}, reminiscent of the Solar System.

\subsection{Mutual inclinations of planets and binary stars} \label{sec:planet-binary}

Among wide ($>100$ au) binaries hosting S-type planets, planet--binary alignment is favored over an isotropic distribution \citep{Christian2022,Dupuy2022}. The most up-to-date study is that of \citet{Zhang2026}, who find that the distribution resembles that of stellar obliquities, comprising distinct aligned and randomly misaligned sub-populations. However, the planets considered are too small for stellar obliquity angles to be measured, precluding a direct comparison between the two angles. They find that close-in binaries (tens of au), on the contrary, appear to host only aligned planets.

\citet{Christian2025} and \citet{Behmard2022} note that planet--binary alignment weakens with increasing planet mass. This finding is consistent with the HEM hypothesis, which could reflect distinct origins for the most massive close-in planets. This interpretation is further supported by the elevated eccentricities of stellar companions in this population relative to field binaries \citep{Morgan2026c}, which play a role in inducing more exotic dynamics \citep{Naoz2016}. Stellar companions are also more common among hot Jupiter hosts \citep{Knutson2014,Ngo2016}, potentially providing a pathway to HEM through stellar, rather than planet--planet, ZKL \citep{Shariat2026,Weldon2026}. However, similar to planetary obliquity, stellar obliquity is not obviously correlated with planet--binary mutual inclination in samples where both angles can be constrained \citep{Rice2024}, nor the elevated companion rates \citep{Ngo2015}.


\subsection{Planet--planet mutual inclinations}

Finally, and most relevant to this work, are planet--planet mutual inclinations, hereafter $\Phi$. Most existing constraints are indirect. In compact multi-transiting systems, transit multiplicity and duration ratios imply typical mutual inclinations of $\sim$2$^\circ$, a cornerstone argument that these systems assembled and evolved within their natal disks \citep{Lissauer2011,Fang2012,Fabrycky2014,Xie2016}. \citet{Masuda2020} similarly inferred a scale of $\sim$10$^\circ$ between inner super-Earths and outer cold Jupiters---relatively low, but larger than in the Solar System. Combining Hipparcos and Gaia astrometry \citep{Brandt2018}, \citet{Xiao2026b} constrained the minimum mutual \textit{sky} inclination $|i_{\rm orb,b} - i_{\rm orb,c}|$, a lower limit on $\Phi$, for similar hierarchical systems. They find a characteristic scale of $\sim$15$^\circ$, and tentative evidence for even lower values when the inner transiting planet is a giant. This trend is opposite to that of Section~\ref{sec:planet-binary} and is difficult to reconcile with ZKL-driven HEM, which should leave inner giants highly inclined relative to their outer companions.  As described in Section \ref{sec:results}, $\Phi$ is a function of $i_{\rm orb}$ and $\Omega$ (longitude of the ascending node) of both planets, not just $i_{\rm orb}$.

Direct measurements of $\Phi$ remain scarce and are limited to individual systems, not surveys like CLS-Gaia. Strong transit-timing variations (TTVs) can constrain $\Phi$ between transiting and non-transiting planets \citep[e.g.,][]{Dawson2014,Masuda2017}, but such systems are rare and the solutions may not be unique \citep{Lammers2026c}. Most similar to this work, joint fits of RVs and astrometry have measured $\Phi$ between non-transiting giant planets in only a few systems. Notable examples are 14~Her with Gaia \citep{BardalezGagliuffi2025,Xiao2025}, and $\upsilon$~And with Hubble Fine Guidance Sensor (FGS) astrometry \citep{McArthur2010}, although FGS inclinations show an unexplained bias toward face-on orbits \citep{Benedict2022}. To date, no population-level measurement of $\Phi$, beyond lower limits, exists for systems of multiple giant planets. Gaia DR4 epoch astrometry, combined with decades of RVs, now makes such a measurement possible, and it is the goal of this work.

\section{Observations} \label{sec:data}


\subsection{RV Observations}

Most of the RVs analyzed in this work were published in  \citet{Rosenthal2021} (CLS-I). The CLS RVs have been extensively characterized, with well-established treatments of instrumental systematics and studies of stellar activity (e.g., \citealt{Isaacson2024}), and have served as a foundation for numerous studies of exoplanet demographics and orbital architectures. The CLS-I RVs were derived from spectra collected using three instruments:\ the HIRES spectrograph at W.\,M.\,Keck Observatory \citep{Vogt1994} between 1996 and 2020, the Hamilton spectrograph at Lick Observatory \citep{Fischer2014} between 1987 and 2012, and the Levy spectrograph \citep{Vogt2014} between 2012 and 2020. Instrumental modifications to HIRES in August 2004 introduced a change in the RV zero point.  While this can be calibrated, we treat pre- and post-upgrade measurements as independent datasets.

To improve constraints on the mutual inclinations, we obtained additional RVs for stars in the 16-star sample from \citet{Handley2026c}, which was identified as particularly amenable to mutual inclination measurements. We here present the new observations for GJ~317, GJ~876 (IL Aqr), HD~12661, HD~128311, HD~141399, HD~145675 (14 Her), HD~156279, HD~168443, HD~169830, HD~183263, HD~37124, HD~82943, and HIP~109388 (GJ 849). Table~\ref{tab:new_rvs} provides a complete list of the RVs used in this work (including the epochs that overlap with CLS-I).


\subsubsection{HIRES RVs} \label{sec:hiresdata}

New RV observations were obtained with HIRES \citep{Vogt1994} on the 10 m Keck I telescope at Maunakea between 2020 and 2026. These observations were conducted as part of the California Planet Search (CPS; \citealt{Howard2010}), which coordinates a broader queue of RV programs using the scheduling algorithms developed for `KPF-Community Cadence' \citep{Lubin2026,Handley2024b,Handley2024a,Petigura2022}. The observing and data reduction procedures for the new RVs are identical to those presented in CLS-I. The ``iodine cell'' method for wavelength calibration and velocity measurement used descend from \citet{Butler1996} and have a systematic noise floor of $\sim$2~m~s$^{-1}$. We note that RV measurements reported here for observations from the CLS-I catalog differ from their published values because the relative weighting of the individual spectral chunks used in the RV extraction changed slightly with additional data\footnote{Therefore, Table~\ref{tab:new_rvs} provides the full HIRES datasets used for these stars with a common RV zero point.}. Exposure times were chosen to match the median values adopted in CLS-I, yielding comparable spectral signal-to-noise ratios (SNRs) and, consequently, similar reported RV uncertainties  (typically 1--3~m~s$^{-1}$).

We obtained at least one new RV measurement for 13 of the 14 stars analyzed below. \cite{Handley2026c} forecast that 16 CLS stars would have true masses and sufficient Gaia DR4 astrometry to detect mutual inclinations between giant planets. Most of the new observations were obtained through time allocated to PI Andrew Howard (programs 2026A\_C332, 2026A\_C333, and 2026B\_C403). Some RVs were obtained by PI Erik Petigura (program 2026A\_U065) and PI Lauren Weiss (programs 2026A\_N012 and 2026B\_N144). We also include observations of these stars obtained through the broader CPS observing queue that were not associated with a specific observing program, with ownership attributed to CPS broadly. Bright CLS stars are frequently observed during twilight or periods of suboptimal weather to make efficient use of otherwise underutilized observing time. These observations are included in our new RV dataset --- thus, the new HIRES RVs span the full baseline after CLS-I (2020--2026).

\subsubsection{APF RVs}

The APF-Levy spectrograph on the 2.4 m telescope at Lick Observatory \citep{Radovan2014,Vogt2014} was used to collect additional RVs for several stars that are sufficiently bright (apparent magnitude $V<7$) in the Northern sky ($\delta>-10^\circ$). APF RVs are determined from the spectra using the same iodine-cell technique as the HIRES observations described in the previous section. The exposure settings used do not differ significantly from the RVs in CLS-I. A typical APF observation has a reported RV uncertainty roughly twice as high as a HIRES observation of the same star. 

The stars with new APF RVs are HD~12661, HD~145675, HD~168443, HD~183263, and HD~37124. The observations were taken under programs lead by PI Andrew Howard (programs 2020A\_A013, 2021B\_A012, 2022A\_A014, 2022B\_A011, 2024B\_A020, 2025A\_A016, 2025B\_A019, 2026A\_A021, and 2026B\_A018) as well as PI Howard Isaacson (programs 2024B\_A018, 2025A\_A001, and 2026A\_A016). We also include any additional observations of these stars obtained from APF public science time --- all are presented in Table \ref{tab:new_rvs}.

\begin{deluxetable}{lcrrr}
\tablecaption{Radial velocity measurements of 13 stars with new data. \label{tab:new_rvs}}
\tablehead{\colhead{Star} & \colhead{Instrument} & \colhead{BJD $-$ 2457000} & \colhead{RV (m s$^{-1}$)} & \colhead{$\sigma_{\rm RV}$ (m s$^{-1}$)}}
\startdata
HD 12661 & Lick & -6168.391600 & -6.98 & 6.08 \\
HD 12661 & Lick & -5972.999020 & 60.46 & 5.64 \\
HD 12661 & Lick & -5845.327150 & -50.50 & 4.66 \\
HD 12661 & Lick & -5844.253910 & -50.52 & 4.91 \\
HD 12661 & HIRES (pre-2004) & -5829.167782 & -78.88 & 1.57 \\
HD 12661 & HIRES (pre-2004) & -5828.268364 & -79.65 & 1.27 \\
HD 12661 & HIRES (pre-2004) & -5827.164830 & -81.94 & 1.43 \\
HD 12661 & HIRES (pre-2004) & -5826.139370 & -85.49 & 1.47 \\
HD 12661 & Lick & -5793.333980 & -78.07 & 4.38 \\
HD 12661 & HIRES (pre-2004) & -5773.250287 & -84.84 & 1.09 \\
\enddata
\tablecomments{(This table is available in its entirety in machine-readable form.)}
\end{deluxetable}

\subsection{Astrometric observations} \label{sec:astrometry}

We queried the DR4 epoch astrometry for each star in our sample from the ESA Gaia Archive on 2026 December 2, making use of its DataLink service (retrieval type \texttt{EPOCH\_ASTROMETRY}, data structure \texttt{DATAMODEL\_GAIA}, VOTable format), one request per DR4 \texttt{source\_id}. The DR4 source of each star came from a cross-match of its DR3 \texttt{source\_id}, which we checked by propagating the DR3 position to the DR4 reference epoch. The data product gives one row per field-of-view transit, and each transit contains the along-scan measurements of the individual astrometric-field CCDs, together with their uncertainties, scan angles, parallax factors, and data quality indicators. The typical number of unique epochs (field-of-view transits) for the stars in our sample was 88 (median; range 51--124), over a time baseline of 5.1--5.4\,yr. This is similar to the predicted sky average for DR4 ($\sim$80; \citealt{Perryman2014,Lammers2026}). 
However, some epochs contained groups of CCD measurements that were noticeably discrepant from each other or were otherwise flagged for reliability by the Gaia team. We implemented a conservative outlier rejection scheme when translating the per-CCD measurements into a single per-epoch measurement. The rejection process is as follows: 

\begin{enumerate}
    \item Reject any epoch with fewer than three CCDs used to generate the Astrometric Global Iterative Solution (AGIS) median (\texttt{used\_by\_agis\_al}).
    \item Reject any CCD that deviates more than $5\sigma$ from the AGIS median reported at that time.
\end{enumerate}

For each remaining epoch, a single AL measurement and error are computed by taking an inverse-variance-weighted mean over the remaining CCDs within that epoch. Among the stars that will be reported here, 255/1196 (or 21\%) of the total epoch measurements are flagged as outliers, and are excluded from all analysis.

\section{RV and Astrometry Modeling} \label{sec:methods}

The CLS-Gaia project focuses on the synergy between epoch astrometry and RVs to model three-dimensional orbits. \cite{Handley2026c} provides a complete description of the methods, which we summarize briefly below.

We fit a model of the Keplerian orbits for multiple planets per star to the time-series radial velocities and epoch astrometry by maximizing the sum of the log-likelihoods for each star. The total log-likelihood is

\begin{equation}
    \ln \mathcal{L}_{\text{tot}} = \ln \mathcal{L}_{\text{ast}} + \, \sum_{k=1}^{N_k} \ln \mathcal{L}_{\text{RV}}^k, \, 
\end{equation}
with $\ln \mathcal{L}_{\text{ast}}$ corresponding to the log-likelihood of the epoch astrometry, and $\ln \mathcal{L}_{\text{RV}}^k$ being that of an RV timeseries for instrument $k$. $N_k$ is the number of RV instruments with data for the star in question (Lick, APF, HIRES pre-upgrade, and/or HIRES post-upgrade). 

All instruments (including Gaia) are given additional error terms (``jitter'') added in quadrature to the reported per-epoch uncertainties, accounting for systematics or astrophysical noise not reflected by those estimates. For the RV instruments, we chose to bin observations on any given instrument at a daily cadence, with the jitter term being added to the post-binning uncertainty. 

The functional form of each likelihood is taken to be Gaussian, i.e., the best solutions minimize the $\chi^2$ statistic of the observables, with consideration given to the fact that the uncertainties may be under-estimated. Among the RV instruments, the observable is the instantaneous RV of the star relative to the Solar System barycenter at each measurement epoch (corrected for secular acceleration); for astrometry, the observable is the location of the star on the plane of the sky, projected onto the along-scan (AL) axis of the Gaia spacecraft's CCDs, averaged to a single value at each epoch (Section \ref{sec:astrometry}). 

The host star's mass $M_\star$ is included as a free parameter. The model for the stellar motion is taken to be the sum of an anomalous Galactic (or otherwise inferred) trajectory, and an orbital component. The former manifests in the RV data as an offset ($\gamma$), trend ($\dot\gamma$), and/or quadratic ($\ddot\gamma$) function of time in the RV times-series. Following CLS-I, \citet{Fulton2021}, and the \texttt{radvel} fitting package \citep{Fulton2018}, for each system, the ideal degree of this polynomial is determined by fitting polynomials to the RV time-series and performing model comparison. A trend term is included if the Bayesian information criterion (BIC) improves by $\Delta \rm BIC=5$ from the flat solution, and a quadratic was included if it was superior to the trend by a further $\Delta \rm BIC=5$. In the astrometric dataset, the anomalous component manifests as a parallax value $\bar\omega$, an offset in the right ascension $\alpha$ and declination $\delta$, and proper-motion components $\mu_\alpha$ and $\mu_\delta$ along those axes, respectively. Astrometric acceleration were not included.

For all systems presented here but one, the observed stellar motion is the sum of non-interacting contributions from the orbiting companions, which each have orbital properties specified by their true mass $m$, eccentricity $e$, period $P$, time of periastron-passage $T_p$, argument of pericenter $\omega$, inclination angle $i_{\rm orb}$, longitude of ascending node $\Omega$, and a secondary-to-primary flux ratio $\epsilon$ to account for flux contamination. In practice, the basis we used for the fitting was
\begin{equation}
        \{ K,\log P,\phi,\cos i_{\text{orb}},\Omega,\sqrt{e} \cos \omega,\sqrt{e} \sin \omega,\log\epsilon \},
\end{equation}
making use of the RV semi-amplitude $K$ in place of the true mass, and the orbital phase $\phi$ in favor of $T_p$. The RV model for each companion as a function of time is taken to be a Keplerian, while the astrometric component is a Keplerian orbit projected onto the sky using the Thieles-Innes formalism (e.g., \citealt{Winn2022,ElBadry2024}). 

For 13 of 14 stars in the sample, the RV data is listed in Table \ref{tab:new_rvs}. For HD~92788, we used the RVs from \cite{Rosenthal2021} because that star did not appear in the \citet{Handley2026c} sample. We adopted uninformative priors for all parameters (including a uniform prior in $\cos i_\text{orb}$, and uniform priors on $\sqrt{e} \cos \omega$ and $\sqrt{e} \sin \omega$) except one. The stellar mass $M_\star$ was given a Gaussian prior based on the values reported in CLS-I which are derived from the spectral template of each star.

Posterior sampling was performed with a dynamic nested sampling algorithm implemented in \texttt{dynesty} \citep{Speagle2020} with 1000 live points. To improve the sampling efficiency, Keplerian systems were fit in two stages. First, we adopted the linearized orbital basis described by \citet{Wright2009_rvlin} and discussed in \citet{Handley2026c}, in which several parameters are estimated analytically at each live point rather than sampled directly\footnote{One limitation of this basis is that it excludes the flux contamination factor $\epsilon$, which is reintroduced in the second stage.}. The nonlinear parameters were sampled by \texttt{dynesty} until the change in evidence was less than $\Delta\ln Z <0.01$. This initial fit serves only to refine the outer bounds of the prior volume, and the posterior distributions in this basis are not what we report.

We use the outer $5\sigma$ bounds on each parameter to define the prior cube for a second round of \texttt{dynesty} fitting with the full basis active and using the same stopping condition of $\Delta \ln Z<0.01$. From this second round, the posterior distributions of each parameter are deduced by weighting the individual samples by their contribution to the evidence. We examined the covariance between parameters by inspecting their corner plots, finding them to be generally Gaussian and independent.

For GJ~876, our procedure differed because we modeled the system using an N-body integrator rather than a Keplerian model to account for the mutual gravitational perturbations of the planets. The importance of planet-planet interactions in interpreting the RVs of this system is well established in previous work \citep{Rivera2005,Rivera2010,Millholland2018}. For each set of orbital parameters specified at a reference epoch\footnote{For easier comparison, we chose the epoch used by \citealt{Rivera2010} --- JD 2450602.093 (TCB).}, we integrated the system over the observational baseline using the \texttt{WHFast} integrator in \texttt{REBOUND}, with a timestep of approximately 2.3~hours (one-twentieth of the innermost planet's orbital period).

We found that including the Lick-Hamilton RVs produced spurious results for this system, and given their relatively large RV uncertainties (${\sim}10$ times that of HIRES), they did not contribute significantly to the fit. Consequently, only HIRES measurements were used for that system\footnote{For consistency, the Lick RVs are also excluded from Table~\ref{tab:new_rvs}.}. Because the linearized orbital basis is not applicable to the N-body model, we enforced $5\sigma$ priors on the parameters reported in \citet{Rivera2010} and uniform otherwise and proceeded directly to nested sampling in the full fitting basis.

\begin{figure*}
    \centering
    \includegraphics[width=1.0\linewidth]{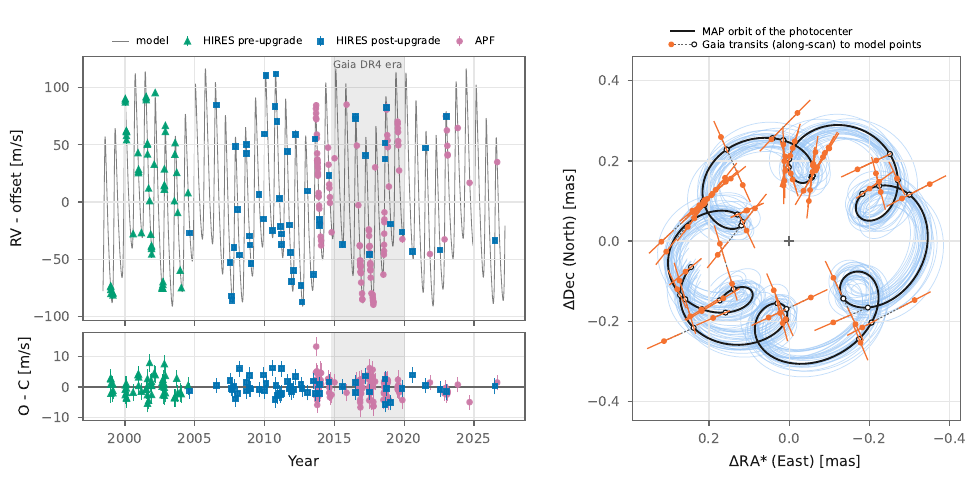}
    \caption{Joint orbit fit to the two planets of HD 12661 using RVs from CLS and Gaia DR4 epoch astrometry. Left, top: nightly-binned RVs from HIRES before (green triangles) and after (blue squares) its 2004 detector upgrade and from APF (pink circles), with the instrumental offsets subtracted, and the maximum-posterior two-planet model (gray line). Error bars include the fitted jitter of each instrument.  Left, bottom: residuals. Right: the orbit of the stellar photocenter on the sky relative to the barycenter, from the same model (black line), with 30 orbits drawn from the posterior (light blue). Each orange point is a Gaia transit (86 in total). The along-scan measurement constrains the position only along the scan direction, so each transit appears as a segment along that direction, with errors indicated and dashed lines connecting to the corresponding model orbit locations.}
    \label{fig:12661_rv_astrometry}
\end{figure*}

Figure \ref{fig:12661_rv_astrometry} shows an example joint fit to RVs and astrometry for the star HD 12661. The two planets have true masses 2.3 and 1.9 $M_{\rm Jup}$ and orbital periods of 262 and 1699 days.  Appendix \ref{sec:summaries} has details about each system analyzed, and Table \ref{tab:planet_parameters} lists the fitted planet masses and orbital parameters.

\section{Mutual Inclination Measurements} \label{sec:results}

\begin{figure*}
    \centering
    \includegraphics[width=1.0\linewidth]{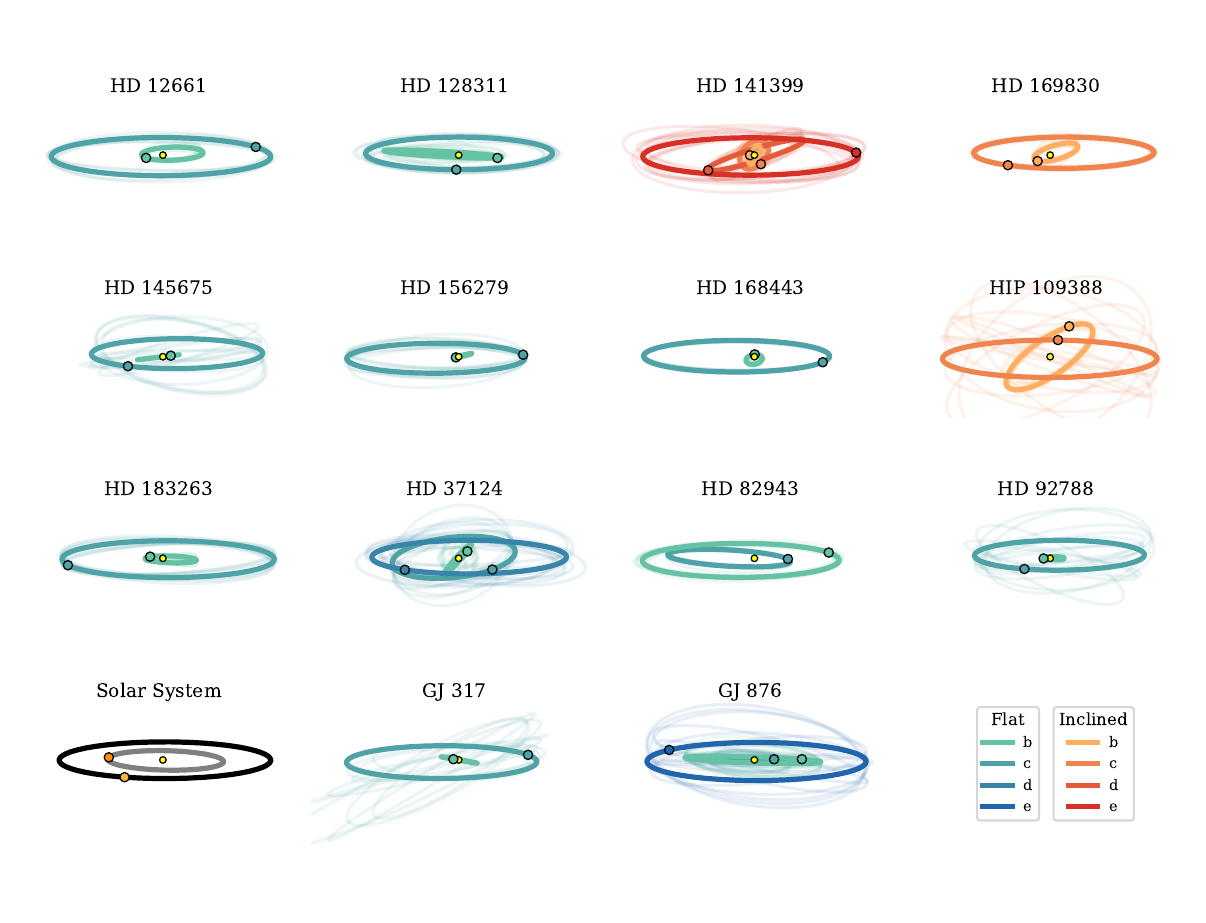}
    \vspace{-1cm}
    \caption{The architectures of giant CLS systems where mutual inclinations are well constrained. Yellow dots indicate the location of the host stars, with darker ellipses denoting the MAP planetary orbits. The coordinate system shown is anchored to the MAP solution of the outermost planets' orbit to make mutual inclination more apparent when observed. Lighter ellipses indicate draws from the posterior. Colored dots indicate the location of pericenter for each orbit. Systems which are dynamically hotter ($3\sigma$ discrepant with $0^\circ$) are indicated with a red-orange palate. A key for deducing the literature name of each planet is given for both color conventions (bottom right). The Solar System is also shown in the bottom left with Jupiter and Saturn. HD~141399 has four giant planets that are prominent in the RVs, but only the planet pair d--e has a measured mutual inclination.  Similarly, only the mutual inclination between planets c--d is measured for the 3-planet giant system orbiting HD~37124.}
    \label{fig:3d_orbits}
\end{figure*}

We applied the joint modeling of Section \ref{sec:methods} to the CLS planetary system data sets. Although we fit all CLS systems with multiple planets, we here report only those with meaningful statistical constraints on mutual inclination angles. The mutual inclination angle between two orbits is given by 
\begin{align}\label{eq:mutualinc}
    \cos{\Phi}= & \,\cos{i_{\text{orb},b}}\cos{i_{\text{orb},c}}\\
 &+\sin{i_{\text{orb},b}}\sin{i_{\text{orb},c}}\cos{(\Omega_b-\Omega_c)}. \notag
\end{align}
The posterior distributions of our joint fits were used to compute the orbit-orbit mutual inclination angle $\Phi$ between planets. Given their inherent isotropic prior, mutual inclinations with large uncertainties are likely to be prior-dominated, and are excluded from this analysis. Our threshold for exclusion was that a Gaussian fit to the posterior distribution must have a $1\sigma$ uncertainty of less than 20$^\circ$. 

\begin{figure*}
    \centering
    \includegraphics[width=0.9\linewidth]{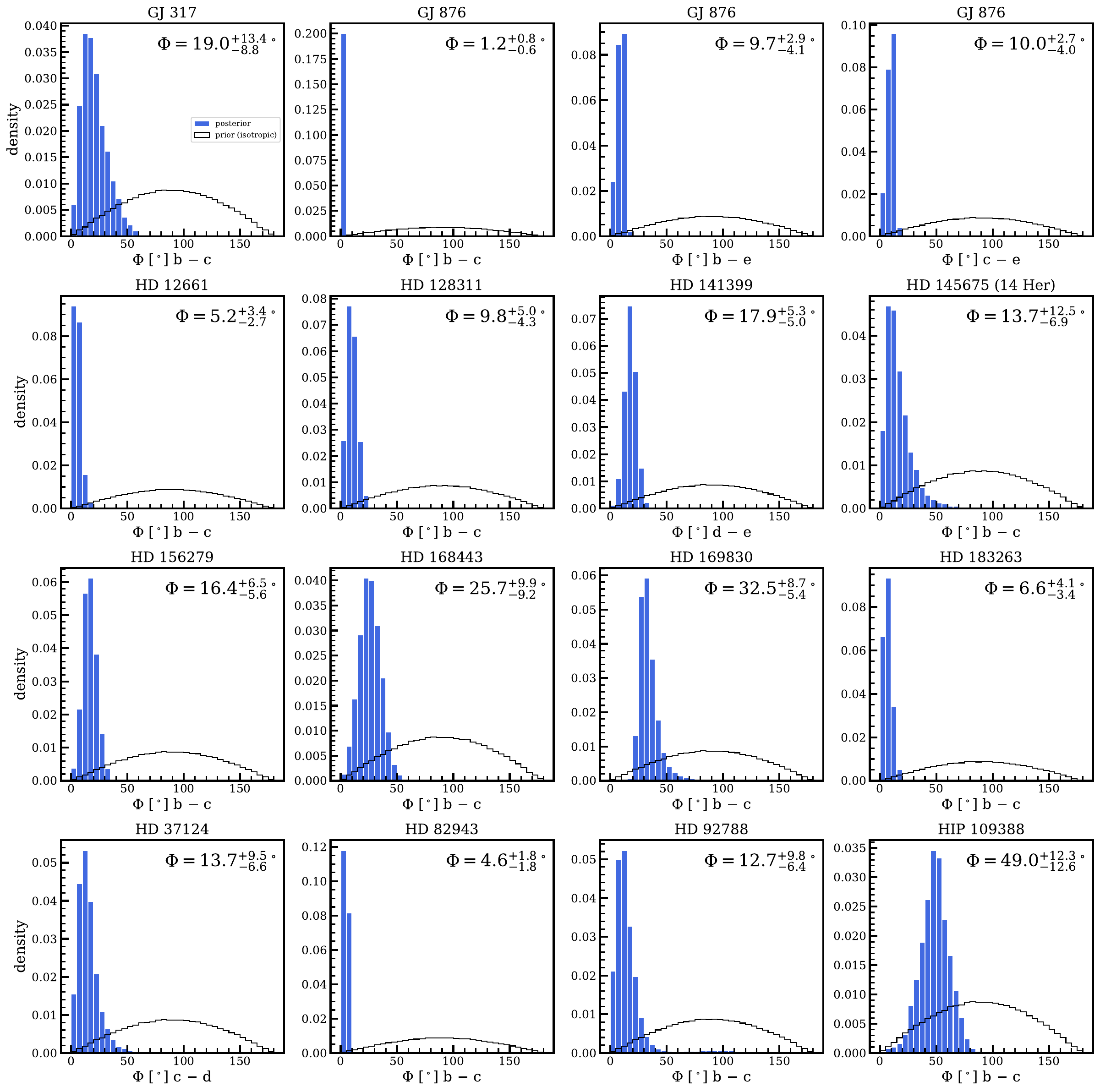}
    \caption{Posterior distributions for reported planet-planet mutual inclinations ($\Phi$) from the CLS-Gaia sample. The isotropic prior is shown to emphasize how the measurements are data-dominated.}
    \label{fig:mutual_inc_grid}
\end{figure*}

\begin{deluxetable}{lr}
\tablecolumns{10}
\tablecaption{Mutual Inclinations of Giant Planet Pairs \label{tab:mutual_inclinations}}
\tablehead{
\colhead{Planet Pair} &
\colhead{$\Phi$ (deg)}
}
\startdata
GJ 317 b--c & $19.0^{+13.6}_{-8.7}$  \\
GJ 876 b--c & $1.2^{+0.8}_{-0.6}$  \\
GJ 876 b--e & $9.7^{+2.9}_{-4.1}$  \\
GJ 876 c--e & $10.0^{+2.7}_{-4.1}$  \\
HD 12661 b--c & $5.2^{+3.5}_{-2.6}$  \\
HD 128311 b--c & $9.8^{+5.0}_{-4.4}$  \\
HD 141399 d--e & $17.9^{+5.3}_{-5.0}$  \\
HD 145675 b--c & $13.7^{+12.6}_{-6.9}$  \\
HD 156279 b--c & $16.4^{+6.5}_{-5.5}$  \\
HD 168443 b--c & $25.6^{+9.9}_{-9.1}$  \\
HD 169830 b--c & $32.5^{+8.6}_{-5.4}$  \\
HD 183263 b--c & $6.6^{+4.1}_{-3.3}$  \\
HD 37124 c--d & $13.7^{+9.7}_{-6.5}$  \\
HD 82943 b--c & $4.6^{+1.8}_{-1.8}$  \\
HD 92788 b--c & $12.7^{+10.0}_{-6.4}$  \\
HIP 109388 b--c & $49.0^{+12.2}_{-12.6}$
\enddata
\end{deluxetable}

Table \ref{tab:mutual_inclinations} lists the mutual inclinations for the 16 planet pairs measured, with additional details in Appendix \ref{sec:summaries}. For the CLS-Gaia sample, we constrained mutual inclinations in 14 unique planetary systems, with 13 of those systems stemming from the \cite{Handley2026c} 16-star sample. In the systems HD~9826, HD~134987, and HD~95128, the astrometric fit qualities were poor owing to lower than expected true masses or higher than expected DR4 errors, and thus mutual inclinations were not measured despite our predictions. We did constrain the mutual inclination in one additional CLS system (HD~92788), bringing the total to 14.  

\begin{figure}
    \centering
    \includegraphics[width=0.95\linewidth]{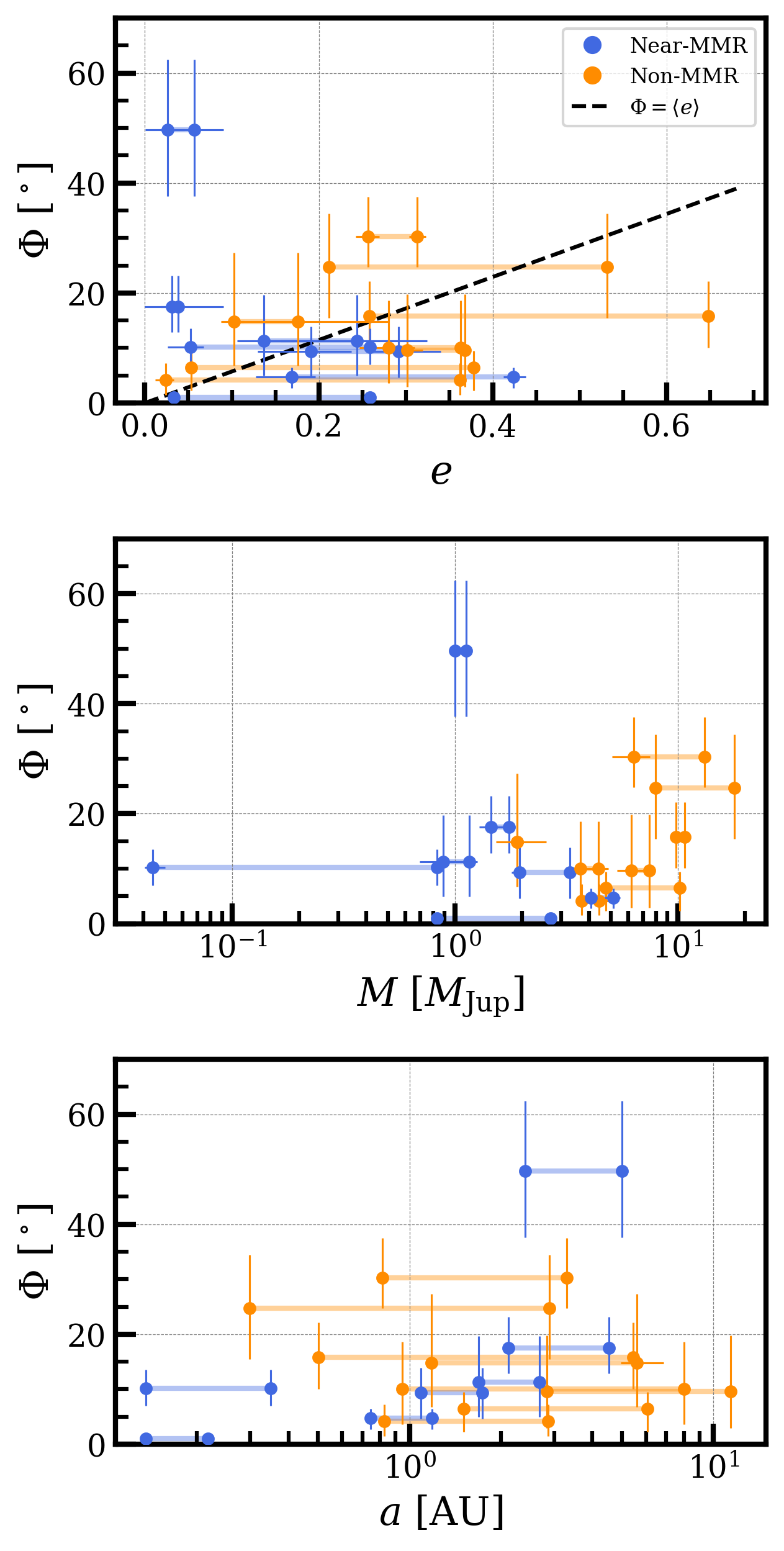}
    \caption{Mutual inclinations as a function of our samples intrinsic properties. Measurements are shown as dumbbells connecting the values of the two planets between which the angle is measured. We differentiate planets which are near MMR and those which are not for consideration. In the top panel, a line corresponding to approximate AMD equipartition is shown (see Section \ref{sec:AMD}.)}
    \label{fig:phi_vs_params}
\end{figure}

The posterior distributions on $\Phi$ are shown in Figure \ref{fig:mutual_inc_grid}. The architectures therein are diverse and representative of the range of outcomes of planet formation and evolution.  They range from highly compact planetary systems near orbital resonances (e.g., GJ~876; we find $\Phi_\text{c,b}=1.2^{+0.8}_{-0.6}$ degrees) to highly hierarchical systems thought to be the byproduct of dynamical processing (e.g., HD 145675 = 14~Her; we find $\Phi_\text{b,c}=14^{+13}_{-7}$ degrees). The mutual inclination angles are shown as a function of several orbital parameters in Figure \ref{fig:phi_vs_params}. By resolving their inclinations, we also tightly constrains their masses, which we include in that figure. No companions in our sample show evidence for flux contamination, consistent with our observation that the maximum mass observed is the planet HD~168443~c with $m=18^{+0.35}_{-0.35}M_\text{J}$, which would provide a negligible flux contribution (e.g., \citealt{Winn2022}).

In the case of HD~145675, the mutual inclination posterior between the two planets was highly bimodal, as is also present in \citet{BardalezGagliuffi2025}. The bimodality arises from the degenerate solutions of $i_{\text{orb},c}$ being either ${\sim}150^\circ$ or ${\sim}30^\circ$, while the inner planet has a definitive $i_{\text{orb},b}=140^\circ$. As a result, a retrograde mode of $\Phi$ exists although it is lower in total posterior density. \citet{Xiao2025} showed with a combination of JWST, Hipparcos-Gaia, and Gaia DR2 constraints that the prograde mode is the definitive solution. For this reason, we exclude the $i_{\text{orb},c}\sim40^\circ$ solution by repeating the fit with the prior $\cos i <0$, equating to a definitively prograde mutual inclination of $\Phi_\text{b,c}=14^{+13}_{-7}$ degrees, which is the value we report.

In systems with three or more planets, we attempted to constrain the angle between each pairwise combination. The GJ~876 system is unique among our sample in that multiple mutual inclination angles are measured at high significance. We find these measurements to be consistent with one another, at $\Phi_\text{b,c}=1.2^{+0.8}_{-0.6}$, $\Phi_\text{b,e}=10^{+3}_{-4}$, and $\Phi_\text{c,e}=10^{+3}_{-4}$, indicating tight coplanarity between the inner two giant planets (c,~b), and minor evidence for misalignment of the outer Uranus-mass planet GJ~876~e at roughly $2\sigma$. In the population analysis, we will include only the $\Phi_\text{c,b}$ and $\Phi_\text{c,e}$ values, as the $\Phi_\text{b,e}$ measurement is geometrically dependent on the other two measurements (and the least precise).

\section{Hierarchical population analysis} \label{sec:hierarchical}

We made use of the best mutual inclination constraints as an ensemble, with which we considered four generating models fit with a hierarchical Bayesian framework:

\begin{itemize}
    \item $\mathcal{M}_1$: Single Rayleigh distribution component
    \item $\mathcal{M}_2$: Gamma distribution
    \item $\mathcal{M}_3$: Mixture of a Rayleigh component and an isotropic component
    \item $\mathcal{M}_4$: Mixture of two Rayleigh components.
\end{itemize}

Rayleigh distributions are a natural choice for mutual inclinations as they generalize Gaussian distributions to the surface of a sphere. For a single Rayleigh component,  Model $\mathcal{M}_1$, the probability density $p_1$ is 
\begin{equation}
    p_1(\Phi \mid \sigma) = \frac{\Phi}{\sigma^2}\exp\left(-\frac{\Phi^2}{2\sigma^2}\right),
\end{equation}
where $\sigma$ is the scale hyperparameter. The Rayleigh distribution has a single peak at the positive value $\Phi_\mathrm{mode}=\sigma$, indicating scatter with a width $\sigma$ about coplanar ($\Phi = 0$).

We also considered a gamma distribution, parametrized by a shape hyperparameter $\alpha$ and a characteristic scale hyperparameter $\theta$. The gamma distribution is more flexible and can accommodate a preference for either zero ($\alpha<1$) or non-zero ($\alpha>1$) mutual inclinations, along with a longer tail than the Rayleigh distribution. It has seen success in modeling the eccentricities of giant planets \citep{Stevenson2025}, which motivates our choice to consider it. The probability density of model $\mathcal{M}_2$ is given by
\begin{equation}
    p_2(\Phi\mid\alpha,\theta) = \frac{\Phi^{\alpha-1}e^{-\Phi/\theta}}{\Gamma(\alpha)\theta^\alpha}.
\end{equation}


Given the prevalence of distinct sub-populations in Section \ref{sec:mutual_ang_momenta}, we also considered mixture models of multiple underlying distributions. To do so, it is helpful to introduce the notation for a probability density renormalized over the interval [$0,\pi$]. Expressed as radians, this reads
\begin{equation}
    \tilde p_j(\Phi \mid\vec{\eta_j}) = \frac{p_j(\Phi \mid\vec{\eta_j})}{\int_0^\pi p_j(\Phi \mid\vec{\eta_j})\,d\Phi},
\end{equation}
where $\vec\eta_j$ is the hyperparameter vector. This form accounts for the fact that values of $\Phi$ above $180^\circ$ cannot appear in our data, while the density of the raw functions (e.g., $p_1$ and $p_2$) do not integrate to unity over that interval. With this in mind, the functional forms of the renormalized $\tilde p_1$ and $\tilde p_2$ become obvious.

The first mixture model we considered is inherited from the stellar obliquity literature (Section \ref{sec:stellar_obliquity}; \citealt{Albrecht2022}). The frequency hyperparameter $f$ describes how likely a value is to be drawn from a Rayleigh distribution with scale $\sigma$, while with probability $1-f$, $\Phi$ is drawn uniformly in $\cos \Phi$. The normalized density of Model $\mathcal{M}_3$ can be written as
\begin{align}
    \tilde p_3(\Phi \mid f,\sigma) = f\cdot\,& \tilde p_1(\Phi\mid\sigma) \\ + &(1-f)\cdot\frac{1}{2}\sin\left(\Phi\right) , \notag
\end{align}
valid when both $\Phi$ and $\sigma$ are expressed in radians. 

With the `flat' population drawn with scale $\sigma_1$, we also considered a model where an inclined sub-population was drawn as an additional Rayleigh with scale $\sigma_2$, rather than uniformly. Thus, the final model $\mathcal{M}_4$ has normalized density given by
\begin{align}
    \tilde p_4(\Phi\mid f,\sigma_1,\sigma_2) = f\cdot\,&\tilde p_1(\Phi\mid\sigma_1) \\ &+ (1-f)\cdot\,\tilde p_1(\Phi\mid\sigma_2), \notag
\end{align}
where we additionally enforce $\sigma_1<\sigma_2$ to keep the components distinct.

Before constructing the likelihood, there are two more corrections to consider. The first involve constraints on $\Phi$ in the GJ~876 system, which has multiple mutual inclination measurements. 

To account for the interdependence of obliquity measurements in the same system, we have excluded $\Phi_\text{c,e}$ from this section. However, the remaining two measurements, $\Phi_\text{c,b}$ and  $\Phi_\text{c,e}$, are not purely independent as their posterior distributions will be correlated. We express the mutual inclinations of a given planetary system as the vector $\vec\Phi=\{\Phi_{p}\}_{p=1}^{N_p}$, where $N_p$ is the number of planet pairs in that system that contribute to the global ensemble (in this case, up to two). The multi-dimensional posterior on the vector $\vec\Phi$ is then written as the product
\begin{equation}
    \tilde p_j(\vec\Phi\mid\vec\eta_j) \equiv \prod_{p=1}^{m_s}\tilde p_j(\Phi_{p}\mid\vec\eta_j),
\end{equation}
which will appear henceforth to generalize our expressions.

The second correction is due to our treatment of each planet's orbit as independent in Section \ref{sec:methods}. This independence instills a uniform prior on the mutual inclination angle in $\cos\Phi$ (consider Equation \ref{eq:mutualinc}). We correct this by dividing by the prior function $\pi$ (once again generalized to a vector), 

\begin{equation}
    \pi(\vec\Phi) = \prod_{p=1}^{N_p} \tfrac12\sin(\Phi_{p}),
\end{equation}
to account for the geometric definitions of the angles. 
The model likelihood may now be constructed. Up to a multiplicative constant (which is identical across the models and thus unnecessary here), the likelihood that any given star $s$ originated from the hyperparameter vector $\vec\eta_j$ under model $\mathcal{M}_j$ scales as
\begin{equation}
\mathcal{L}_s(\vec\eta_j\mid\mathcal{M}_j) \propto \int \frac{\tilde p_j(\vec\Phi\mid\vec\eta_j)}{\pi(\vec\Phi)}\,p_s(\vec\Phi\mid\mathcal{D})\,d\vec\Phi,
\end{equation}
where $p_s(\vec\Phi\mid\mathcal{D})$ is the posterior distribution on $\vec\Phi$ for star $s$, given the data $\mathcal{D}$. The total log-likelihood of a given hyperparameter vector is then computed by summing $\ln \mathcal{L}_s$ over all the stars in the sample, i.e., 
\begin{equation}
    \ln\mathcal{L}^\mathcal{M}_j = \sum_s \ln \mathcal{L}_s(\vec\eta_j\mid\mathcal{M}_j).
\end{equation}

\begin{figure}
    \centering
    \includegraphics[width=0.9\linewidth]{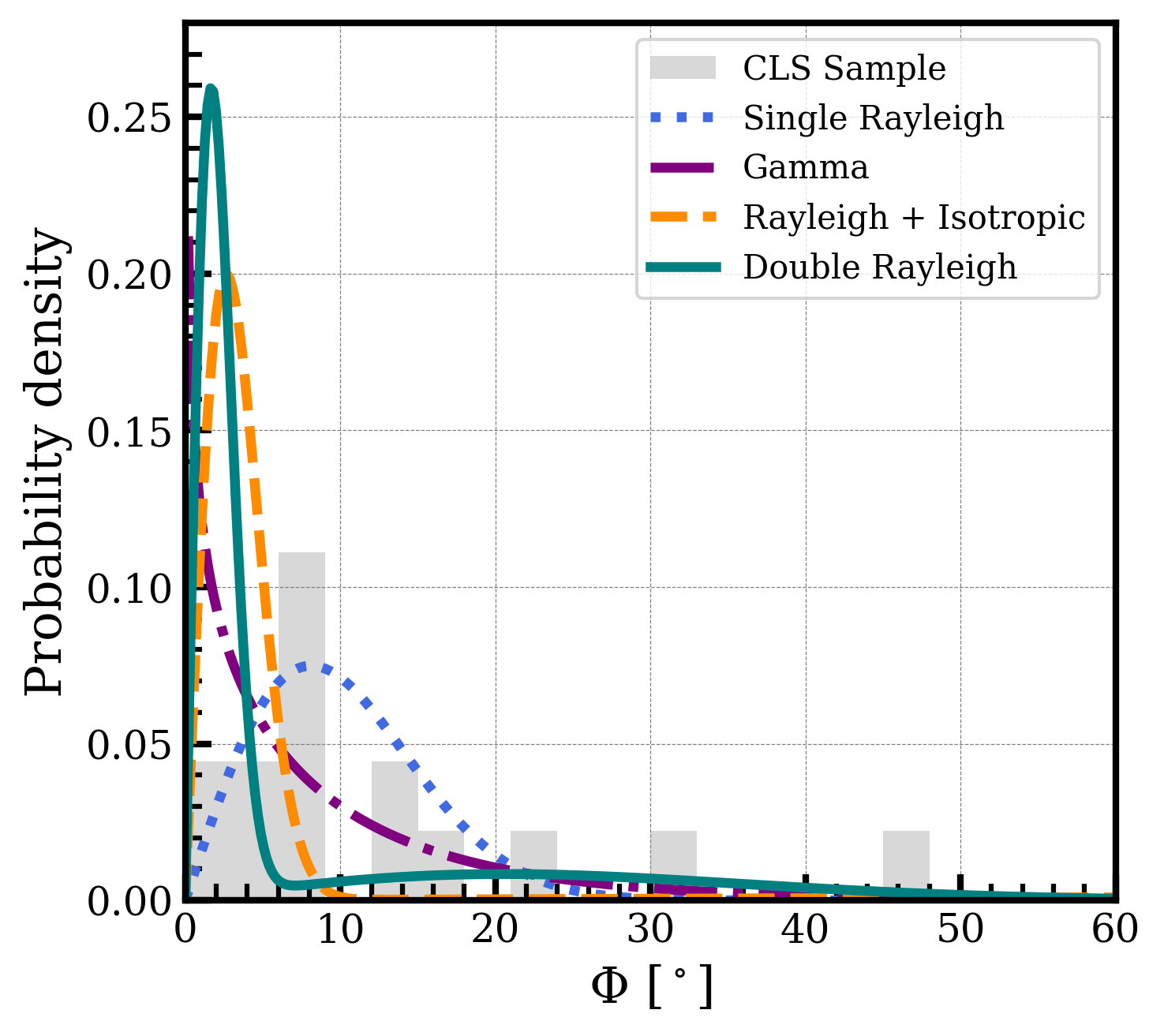}
    \caption{The CLS mutual inclinations $\Phi$ presented in this work as a (gray) histogram. Note that the median of each planet pair's mutual inclination measurement is shown, a positive definite quantity that is biased away from $\Phi = 0$ by measurement uncertainty when that is the true value.  Each model in Section \ref{sec:hierarchical} is shown with the best fit hyperparameters from Table \ref{tab:model_comparison}. The mixture model of two Rayleigh components ($\mathcal{M}_4$) is the preferred model.}
    \label{fig:ensemble}
\end{figure}

To fit the models, the log-likelihood was sampled in \texttt{dynesty} \citep{Speagle2020} using 200 live points and the `rwalk' sampling method. We used wide, uninformative priors on all the hyperparameters. Along with posterior distributions of these hyperparameters, \texttt{dynesty} directly reports the evidence ($\ln Z$) for model comparison. The priors, posteriors, and evidence are summarized in Table \ref{tab:model_comparison}, and the models are plotted with their best fit parameters in Figure \ref{fig:ensemble}.

\begin{deluxetable*}{l c c c c c}
\tablecaption{Population model priors, posteriors, and log-evidence. \label{tab:model_comparison}}
\tablehead{
\colhead{Model} & \colhead{Parameter} & \colhead{Units} & \colhead{Prior} & \colhead{Posterior} & \colhead{$\ln Z$}
}
\startdata
$\mathcal{M}_1$ & $\sigma$ & deg & $\mathcal{U}(0.1, 60.0)$ & $8.1^{+1.8}_{-1.5}$ & $-57.5 \pm 0.2$ \\
$\mathcal{M}_2$ & $\alpha$ & -- & $\mathcal{U}(0.1, 10.0)$ & $0.72^{+0.41}_{-0.24}$ & $-54.6 \pm 0.2$ \\
 & $\beta$ & deg & $\mathcal{U}(0.5, 60.0)$ & $11.7^{+12.2}_{-4.7}$ &  \\
$\mathcal{M}_3$ & $f$ & -- & $\mathcal{U}(0, 1)$ & $0.87^{+0.07}_{-0.10}$ & $-57.1 \pm 0.2$ \\
 & $\sigma$ & deg & $\mathcal{U}(0.1, 60.0)$ & $2.6^{+2.2}_{-1.4}$ &  \\
$\mathcal{M}_4$ & $f$ & -- & $\mathcal{U}(0, 1)$ & $0.71^{+0.16}_{-0.18}$ & $-53.7 \pm 0.2$ \\
 & $\sigma_1$ & deg & $\mathcal{U}(0.1, 60.0)$, $\sigma_1\le\sigma_2$ & $1.7^{+1.7}_{-1.0}$ &  \\
 & $\sigma_2$ & deg & $\mathcal{U}(0.1, 60.0)$, $\sigma_1\le\sigma_2$ & $20.3^{+14.1}_{-7.0}$ &  \\
\enddata
\end{deluxetable*}

The model with the highest evidence is $\mathcal{M}_4$, the mixture distribution of two Rayleigh components. It is strongly preferred to both the single component model ($\Delta \ln Z = 3.8$) and the aligned-isotropic model ($\Delta \ln Z = 3.4$). A gamma distribution provides a reasonable but slightly disfavored fit ($\Delta \ln Z = 0.8$), which may be due to its high flexibility. Thus, the double Rayleigh mixture is referred to as the preferred model in this work, although we remark that a gamma distribution is not ruled out.

\begin{figure}
    \centering
    \includegraphics[width=1.0\linewidth]{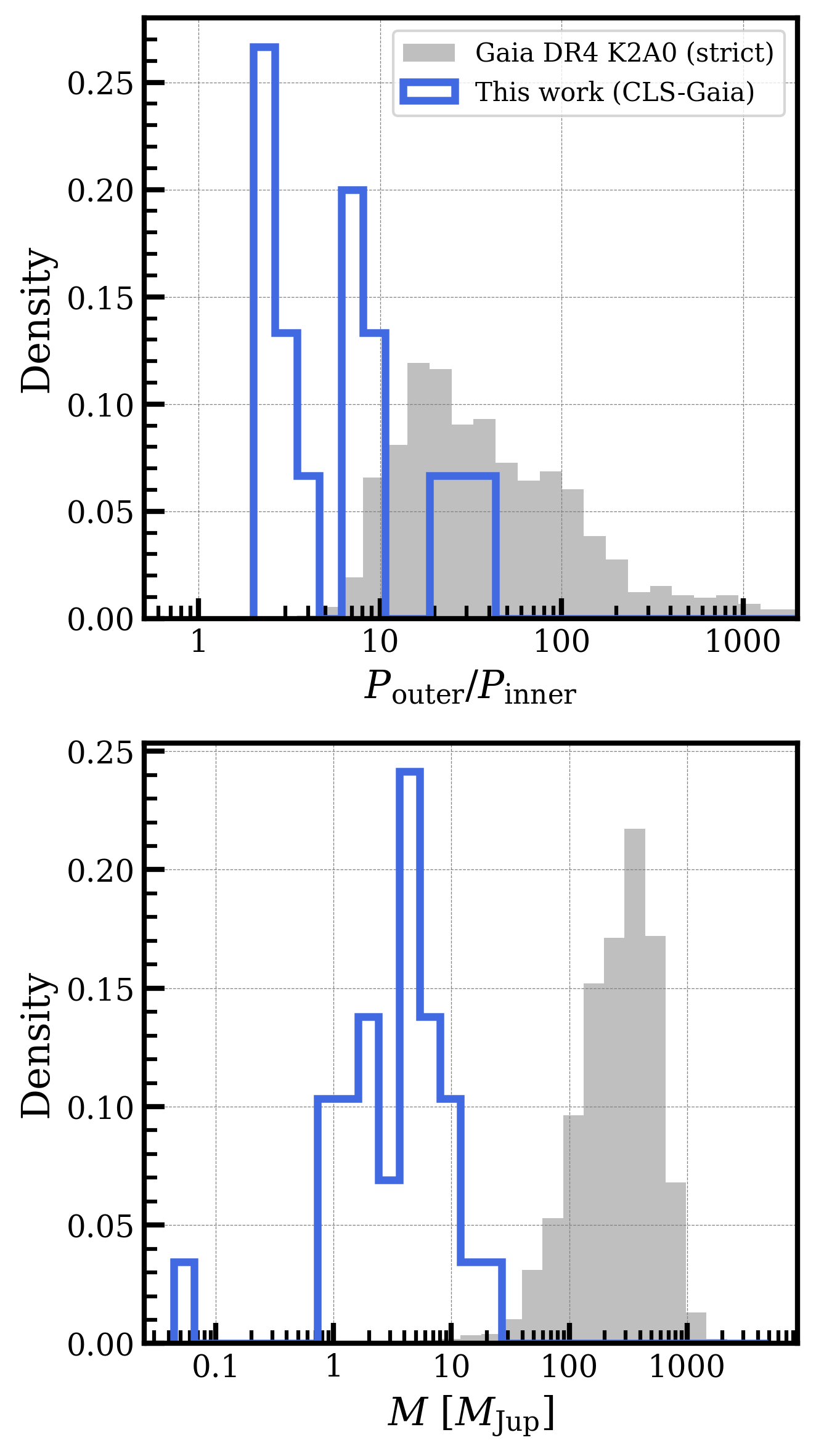}
    \caption{A comparison between the sample properties of this work (blue) and the mutual inclination targets of \citet{GaiaCollaboration2026} (K2A0, in which we use their `strict' sample with quality cuts; gray). The top panel shows the period ratio between the inner and outer companion to the host star, which measures how compact (small values) or hierarchical (large values) the systems are. The bottom shows true planetary masses, and includes both the inner and outer companions at once.}
    \label{fig:cls_vs_k2a0}
\end{figure}

\section{Discussion} \label{sec:discussion}

\subsection{Complementary work} 

In \citet{GaiaCollaboration2026}, the mutual inclination distribution is inferred for a large sample of ``non-single star companions'', mostly low-mass stars, some brown dwarfs, and a few planets. The mutual inclination distribution of these massive bodies is a useful point of comparison. \citet{GaiaCollaboration2026} find that three-body systems are generally aligned with $\Phi\approx0^\circ$, with mutual inclinations rarely appearing above $60^\circ$. They also identify a second peak at $45^\circ$, which is much higher than the secondary population preferred by our model, but the evidence is tentative, making the distributions qualitatively compatible.

To facilitate the comparison, we recreated their sample by querying the Gaia Archive for the \texttt{nss\_multiple\_orbits} table, and selected the rows with a solution type (\texttt{OrbitalAlternativeMultiple}) of K2A0, which indicates a star exhibits strong evidence for two orbiting companions. We applied the same quality cuts as detailed in Table 2 of \citet{GaiaCollaboration2026}, which enforces that the parameter uncertainties and covariances must be available, leaving 730 systems (an exact match). Figure \ref{fig:cls_vs_k2a0} shows the masses and period ratios of the companions in the K2A0 and CLS-Gaia samples.

The studies overlap mildly in period ratios, with the K2A0 sample consisting predominantly of hierarchical systems (ratios of several tens or hundreds) in which short-period low-mass stars are accompanied by distant companions at several au distances. By splitting their sample about $P_\text{outer}/P_\text{inner}=30$, \citet{GaiaCollaboration2026} find that highly hierarchical systems show evidence of distinct peaks in mutual inclination at ${\sim}40^\circ$ and ${\sim}140^\circ$, which may be relevant to HEM, while the more compact systems do not show evidence for the retrograde peak. Within the period ranges CLS-Gaia can probe (all of which are on the lower end of their cut), we find no correlation with the magnitude of the period ratio of the planets. 

The companions of the two studies are nearly independent in mass, with no overlap outside of low-mass brown dwarfs (10--20$M_\text{Jup}$). Thus, the CLS-Gaia sample probes the mutual inclination distribution mostly attributed to traditional planets, while the K2A0 sample provides a complementary probe of high-mass companions as they trend towards a stellar nature. With this context in mind, it is striking that the observed mutual inclination distributions are similar. Bridging this comparison elsewhere, the two-Rayleigh mixture model preferred in this work is consistent with that observed among planet-binary orbital mutual inclinations, as determined by \citet{Zhang2026} (Section \ref{sec:planet-binary}). These planet-binary measurements sit somewhat intermediate between CLS-Gaia and K2A0. The scale we measure for the inclined distribution, $\sigma_2\approx20^\circ$, is indeed consistent with their result of $\sigma_2=24^{+9}_{-7}$ degrees, although they find evidence of a very misaligned uniform distribution component, which we do not. 

In their totality, these results paint the picture that planet--planet orbital misalignments are generally small, with mutual inclination arising when outer companions are very massive and particularly distant. More measurements of planet--planet pairs in highly hierarchical planetary architectures would be necessary to complete the interpretation.

\subsection{Angular momentum deficit equipartition} \label{sec:AMD}

For random processes which drive planetary systems towards thermal equilibrium, one may expect\footnote{A more detailed discussion can be found in \citet{Handley2026c}.} to observe equality between the two forms of angular momentum deficit (AMD). AMD describes the deviation of a system from the highest angular momentum state, in which all bodies are in a circular and coplanar configuration. Equipartition can be probed observationally if eccentricities and mutual inclinations can be measured as commensurable. Near-parity between eccentricity and inclination has been noted in N-body simulations of planetesimals \citep{Wetherill1980,Ida1992}, in analysis of the Kepler multiplanet systems \citep{Fabrycky2014,Xie2016}, and in observations of debris-disk geometries \citep{Daley2019,Zawadzki2026}, motivating a search within the CLS-Gaia giant planet sample.

We examined the 15 measurements from the ensemble analysis for strong evidence of equipartition, which we did not find (consult Figure \ref{fig:phi_vs_params}) but cannot rule out. Although we lack the sample size  to fully explore this effect, it is interesting that among pairs of planets far from MMR (8/15), $\Phi$ is seen to increase with $e$, and all the systems are consistent with AMD equipartition (specifically, $\Phi$ and $e$ at a 1:1 ratio). Meanwhile, the systems near a period commensurability (7/15) are either eccentric or mutually inclined, but not both. If confirmed, this may indicate that those near MMR are dynamically sculpted by secular resonances that excite a single degree of freedom. On the other hand, those far from MMR may have experienced mild planet--planet scattering that populates both modes more evenly, leading to AMD equipartition.

\begin{acknowledgements}

L.B.H.\ and A.S.\ acknowledge support from the National Science Foundation through the Graduate Research Fellowship Program under Grant No. 2139433. This work was supported by NASA Keck PI Data Award 80NSSC25K0188, administered by the NASA Exoplanet Science Institute.

Some of the data discussed herein were obtained at the W.\,M.~Keck Observatory, which is operated as a scientific partnership among the California Institute of Technology, the University of California, and the National Aeronautics and Space Administration. The Observatory was made possible by the generous financial support of the W. M. Keck Foundation.


This work has made use of data from the European Space Agency (ESA) mission Gaia (\url{https://www.cosmos.esa.int/gaia}), processed by the Gaia Data Processing and Analysis Consortium (DPAC, \url{https://www.cosmos.esa.int/web/gaia/dpac/consortium}). Funding for the DPAC has been provided by national institutions, in particular the institutions participating in the Gaia Multilateral Agreement.


\end{acknowledgements}

\facilities{Keck I (HIRES), Automated Planet Finder (Levy), Lick (Hamilton), Gaia}

\software{
    \texttt{astropy} \citep{astropy:2013,astropy:2018,astropy:2022},
    \texttt{astroquery} \citep{astroquery},
    \texttt{dynesty} \citep{Speagle2020},
    \texttt{gaiamock} \citep{ElBadry2024},
    \texttt{Matplotlib} \citep{matplotlib},
    \texttt{NumPy} \citep{numpy},
    \texttt{pandas} \citep{pandas},
    \texttt{REBOUND} \citep{Rein2012,Rein2015},
    \texttt{SciPy} \citep{scipy}.
}

\appendix

\section{Individual Target Summaries} \label{sec:summaries}

Table \ref{tab:planet_parameters} gives the orbital parameters and masses of the planets fit and the subsections below provide discussions about individual systems.

\subsection{GJ~317}

GJ~317 is an M3.5 V star with a mass of $M=0.4M_\odot$, which hosts the two giant planets GJ~317~b and GJ~317~c on 700 and ${\approx}10000$ day orbits \citep{Johnson2007,Bryan2016}. We measured the true masses of these planets to be 1.9 and 2.5 Jupiter masses, respectively. Our constraint on the mutual inclination of $19.0^{+13.6}_{-8.7}$ degrees is the first in the literature and is consistent with orbital alignment, despite the fact that the planets have a large period ratio. Along with the low eccentricities of the system ($e_\text{b}=0.11$,~$e_\text{c}=0.2$), GJ~317 is consistent with a quiescent history of evolution.

\subsection{GJ~876}

GJ 876 (IL Aqr) is an M4 V star with a mass of $M=0.37M_\odot$, which hosts four planets: an inner super-Earth GJ~876~d on a 1.9 day orbit, and three giant planets GJ~876~c, GJ~876~b, and GJ~876~e locked in a 4:2:1 Laplace resonance, on 30, 61, and 124 day orbits \citep{Marcy1998,Marcy2001_876,Rivera2005,Rivera2010}. We measured the true masses of the giant planets to be 0.83, 2.68, and 0.05 Jupiter masses for c, b, and e respectively, in close agreement with the independent dynamical masses of \citet{Correia2010}. Our mutual inclination constraints of $1.2^{+0.8}_{-0.6}$ (b-c), $10.0^{+2.7}_{-4.1}$ (c-e), and $9.7^{+2.9}_{-4.1}$ (b-e) degrees confirm the near-coplanarity required for the resonance's long-term stability, consistent with the stability-imposed upper limits of \citet{Nelson2016} and the first-ever exoplanet mutual inclination measurement of \citet{Bean2009}. Alongside the system's modest eccentricities ($e_\text{b}=0.03$,~$e_\text{c}=0.26$,~$e_\text{e}=0.05$), GJ~876 is consistent with a dynamically rich but long-term stable history.

\subsection{HD~12661}

HD 12661 is a G6 V star with a mass of $M=1.08M_\odot$, which hosts two giant planets HD~12661~b and HD~12661~c on 262 and 1698 day orbits \citep{Fischer2001,Fischer2003}. We measured the true masses of these planets to be 4.4 and 3.7 Jupiter masses, respectively. Our mutual inclination constraint of $5.2^{+3.4}_{-2.7}$ degrees is the first in the literature, and confirms a near-coplanar configuration well below the $\gtrsim45$ degree threshold required for ZKL, plausibly supporting the secular resonance identified by \citet{Lee2003}. Alongside the inner planet's substantial eccentricity ($e_\text{b}=0.36$) and the outer planet's near-circular orbit ($e_\text{c}=0.02$), HD~12661 is consistent with being shaped by strong secular coupling without orbital misalignment.

\subsection{HD~128311}

HD 128311 is a chromospherically active K0 V star with a mass of $M=0.84M_\odot$, which hosts two giant planets, HD~128311~b and HD~128311~c, on 454 and 916 day orbits \citep{Butler2003,Vogt2005}. We measured the true masses of these planets to be 1.9 and 3.3 Jupiter masses, respectively, with the mass of c within ${\sim}1.2\sigma$ of the independent astrometric value from \citet{McArthur2014}. Our mutual inclination constraint of $9.8^{+5.0}_{-4.4}$ degrees is the first in the literature, and directly confirms the coplanarity that has been inferred from the systems proximity to resonance in the RVs \citep{Rein2015_128311}. Given the system's substantial eccentricities ($e_\text{b}=0.30$,~$e_\text{c}=0.18$), it remains an active subject of debate whether its planet pair is trapped in a true 2:1 MMR or a more fragile near-commensurability.

\subsection{HD~141399}

HD~141399 is a slightly evolved K0 V star with a mass of $M=1.09M_\odot$, which hosts four giant planets, HD~141399~b, c, d, and e \citep{Vogt2014star}, on 94, 202, 1070, and $\sim$3300 day orbits. We measured the true masses of d and e, whose inclinations are well constrained, to be 1.7 and 1.5 Jupiter masses respectively; the more weakly-constrained inner planets b and c have true masses of 0.5 and 1.4 Jupiter masses. Our mutual inclination constraint for the d-e pair, $17.9^{+5.3}_{-5.0}$ degrees (the only precisely measured pair) may represent a departure from the strict coplanarity assumed in prior habitable-zone stability simulations by \citet{Kane2023}. With low eccentricities measured for all four planets ($e_\text{b}=0.06$,~$e_\text{c}=0.05$,~$e_\text{d}=0.03$,~$e_\text{e}=0.07$), HD~141399 appears dynamically quiescent at the level we can presently constrain.

\subsection{HD~145675}

HD~145675 (14 Her) is a K0 V star with a mass of $M=0.97M_\odot$, which hosts two giant planets, HD~145675~b and HD~145675~c \citep{Butler2003,Rosenthal2021}, on 1766 and $\approx14400$ day orbits. We measured the true mass of b to be 7.4 Jupiter masses, resolving its orbital inclination to $i_\text{b}\approx140$ degrees, in agreement with the inclinations found by \citet{Benedict2023} and \cite{BardalezGagliuffi2021}; the true mass of c, 6.4 Jupiter masses, is likewise consistent with \citet{BardalezGagliuffi2025}. Our mutual inclination constraint of $13.7^{+12.5}_{-6.9}$ degrees is only slightly non-zero, and clearly below the value of $35.3^{+6.8}_{-7.3}$ degrees reported by \citet{Xiao2025}. Our measurement alone does not reinforce the original conclusion that this system is strongly misaligned, although a joint fit with all the data available (including JWST and Hipparcos-Gaia) will be necessary to resolve the tension. Given the high eccentricities of both planets ($e_\text{b}=0.37$,~$e_\text{c}=0.30$), HD~145675 does exhibit properties of a dynamically active system.

\subsection{HD~156279}

HD~156279 hosts two massive giant planets, HD~156279~b and HD~156279~c, on 133 and ${\approx}4700$ day orbits, around a $M=0.96M_\odot$ star \citep{Diaz2012,Bryan2016}. We measured the true masses of these planets to be 9.9 and 10.8 Jupiter masses, respectively. Our mutual inclination constraint of $16.4^{+6.5}_{-5.5}$ degrees is the first dynamical constraint for this system. Given the inner planet's significant eccentricity ($e_\text{b}=0.65$) alongside the outer planet's more moderate orbit ($e_\text{c}=0.26$), HD~156279 appears to be a dynamically excited yet coplanar system.

\subsection{HD~168443}

HD~168443 is a bright G6 IV subgiant with a mass of $M=1.04M_\odot$, which hosts two companions, HD~168443~b and HD~168443~c, on 58 and 1749 day orbits \citep{Marcy1999,Marcy2001_168443}. We measured the true masses of these objects to be 8.0 and 18.0 Jupiter masses, respectively. The measurement of planet c is lower than that of \citet{Reffert2011}, which was based on a Hipparcos astrometric inclination of $i_\text{orb,c}\approx30^\circ$, which our fit does not reproduce. Our mutual inclination constraint of $25.7^{+9.9}_{-9.2}$ degrees is the first for this system, and reveals evidence for misalignment. With a substantially eccentric inner companion ($e_\text{b}=0.53$) and a more moderate outer orbit ($e_\text{c}=0.21$), HD~168443 may have experienced an active dynamical history.

\subsection{HD~169830}

HD~169830 is a metal-rich F7V star with a mass of $M=1.41M_\odot$, which hosts two eccentric giant planets, HD~169830~b and HD~169830~c \citep{Naef2001,Mayor2004}, on 226 and 1839 day orbits. We measured the true mass of b to be 6.2 Jupiter masses and the true mass of c to be 13.2 Jupiter masses, higher than the astrometric mass of \citet{Philipot2023} (8.9 Jupiter masses). Our mutual inclination of $32.5^{+8.7}_{-5.4}$ degrees sits near but below the $\gtrsim45$ degree Kozai-Lidov threshold studied as an origin of the system by \citet{Libert2009}, placing this eccentric system ($e_\text{b}=0.31$,~$e_\text{c}=0.26$) in an interesting regime.

\subsection{HD~183263}

HD~183263 is a metal-rich star with a mass of $M=1.17M_\odot$, which hosts two giant planets, HD~183263~b (discovered by Marcy et al. 2005) and HD~183263~c (confirmed by Wright et al. 2009, after being only tentatively identified elsewhere), on 625 and ${\approx}5000$ day orbits \citep{Marcy2005,Wright2009}. We measured the true masses of these planets to be 4.8 and 10.3 Jupiter masses, respectively. Our mutual inclination constraint of $6.6^{+4.1}_{-3.3}$~degrees is the first, and is consistent with coplanarity. The inner planet's substantial eccentricity ($e_\text{b}=0.38$) contrasts the outer planet's nearly circular orbit ($e_\text{c}=0.05$).

\subsection{HD~37124}

HD~37124 is a G4 IV-V star with a mass of $M=0.81M_\odot$, which hosts three giant planets, HD~37124~b, c, and d, on 154, 889, and 1770 day orbits -- with the outer two sitting near a 2:1 period commensurability \citep{Butler2003,Vogt2005}. We measured the true mass of b, c and d to be 0.7 and 0.9, and 1.2 Jupiter masses. We reliably measure the mutual inclination between only the c-d pair, giving $13.7^{+9.5}_{-6.6}$ degrees. This sits comfortably within the $\lesssim30^\circ$ dynamical upper limit found by \citet{Wright2011}. With low-to-moderate eccentricities throughout ($e_\text{b}=0.04$, $e_\text{c}=0.14$, $e_\text{d}=0.23$), HD~37124 is broadly consistent with a stable, coplanar, and near-resonant configuration.

\subsection{HD~82943}

HD~82943 is a metal-rich, roughly solar-mass F/G dwarf ($M=1.15M_\odot$) hosting two giant planets, HD~82943~c (inner) and HD~82943~b (outer), on 220 and 442 day orbits in a likely 2:1 mean-motion resonance \citep{Mayor2004}. We measured the true mass of c to be 5.1 Jupiter masses, within $1\sigma$ of the coplanar dynamical mass (4.78 Jupiter masses) from \citet{Tan2013}. We find the true mass of b, 4.1 Jupiter masses, is $\sim3\sigma$ below their corresponding value (4.8 Jupiter masses). Our mutual inclination constraint of $4.6^{+1.8}_{-1.8}$ degrees directly confirms the the coplanarity assumed by \citet{Tan2013}, and is consistent also with the debris disk alignment to the stellar equator in \citet{Kennedy2013}. Given the system's eccentricities ($e_\text{c}=0.43$, $e_\text{b}=0.16$), HD~82943 is an interesting testbed for convergent disk migration.

\subsection{HD~92788}

HD~92788 is a metal-rich G5 V star with a mass of $M=1.07M_\odot$, which hosts two giant planets, HD~92788~b and HD~92788~c, on 326 and ${\approx}$8000 day orbits \citep{Fischer2001}. We measured the true masses of these planets to be 4.4 and 3.7 Jupiter masses, respectively. Our mutual inclination constraint of $12.7^{+9.8}_{-6.4}$ degrees is the first. The eccentricities of $e_\text{b}=0.36$ and $e_\text{c}=0.28$ may induce secular behavior depending on the true orbital period of the outer planet (which is poorly constrained), but the system does not appear to deviate from coplanarity.

\subsection{HIP~109388}

HIP~109388 (GJ~849) is an M3.5 V star with a mass of $M=0.50M_\odot$, which hosts two giant planets, HIP~109388~b and HIP~109388~c, on 1933 and 5794 day orbits \citep{Butler2006,Montet2014}. We measured the true masses of these planets to be 1.1 and 1.0 Jupiter masses, respectively. Our mutual inclination constraint of $49.0^{+12.3}_{-12.6}$ degrees is the first for this system, and reveals a misalignment which is the largest in our sample. We remark that the inclination of planet c is not particularly well-constrained ($i_\text{orb,c}=94^{+21}_{-21}$ degrees), and additional data may allow a more precise measurement. With low eccentricities for both planets ($e_\text{b}=0.03$,~$e_\text{c}=0.06$), HIP~109388 pairs a dynamically cold orbital architecture with a substantially misaligned orbital plane, a combination that may point toward a past interaction with strong secular dynamics.

\begin{deluxetable*}{lrrrrrrrrr}
\tablecolumns{10}
\tablecaption{Fitted Planet Parameters (14 systems, mutual inclinations constrained to $<20^\circ$ precision) \label{tab:planet_parameters}}
\tablehead{
\colhead{Planet} & 
\colhead{$M_p$} & 
\colhead{$P$} & 
\colhead{$a$} & 
\colhead{$e$} & 
\colhead{$\omega$} & 
\colhead{$\sqrt{e} \cos{\omega}$} & 
\colhead{$\sqrt{e} \sin{\omega}$} & 
\colhead{$\Omega$} & 
\colhead{$i_\mathrm{orb}$} \\
\colhead{} & 
\colhead{($M_\mathrm{J}$)} & 
\colhead{(days)} & 
\colhead{(au)} & 
\colhead{} & 
\colhead{(deg)} & 
\colhead{} & 
\colhead{} & 
\colhead{(deg)} & 
\colhead{(deg)} 
}
\startdata
HD 12661 b & $4.39 \pm 0.52$ & $262.358 \pm 0.014$ & $0.8232 \pm 0.0105$ & $0.3622 \pm 0.0041$ & $299.23 \pm 0.67$ & $0.2939 \pm 0.0062$ & $-0.5251 \pm 0.0048$ & $129.4^{+6.6}_{-6.7}$ & $31.3^{+4.8}_{-3.5}$ \\
HD 12661 c & $3.69 \pm 0.17$ & $1697.770 \pm 2.063$ & $2.859 \pm 0.037$ & $0.0233 \pm 0.0106$ & $113.26 \pm 29.60$ & $-0.0565 \pm 0.0610$ & $0.1198 \pm 0.0453$ & $124.0^{+3.5}_{-3.4}$ & $30.0^{+1.5}_{-1.4}$ \\
HD 128311 b & $1.95 \pm 0.14$ & $454.395 \pm 0.670$ & $1.090 \pm 0.013$ & $0.2993 \pm 0.0419$ & $67.68 \pm 10.66$ & $0.2057 \pm 0.0976$ & $0.4955 \pm 0.0443$ & $85.4^{+5.0}_{-5.3}$ & $76.1^{+4.8}_{-4.7}$ \\
HD 128311 c & $3.27 \pm 0.09$ & $915.940 \pm 1.258$ & $1.740 \pm 0.020$ & $0.1757 \pm 0.0569$ & $358.65 \pm 23.00$ & $0.3845 \pm 0.0963$ & $-0.0087 \pm 0.1360$ & $93.0^{+1.8}_{-1.9}$ & $79.1^{+1.7}_{-1.7}$ \\
HD 141399 b & $0.631 \pm 0.323$ & $94.387 \pm 0.014$ & $0.4179 \pm 0.0071$ & $0.0582 \pm 0.0134$ & $201.37 \pm 13.34$ & $-0.2173 \pm 0.0341$ & $-0.0850 \pm 0.0510$ & $136.3^{+128.0}_{-74.3}$ & $86.3^{+39.9}_{-39.7}$ \\
HD 141399 c & $1.41 \pm 0.10$ & $201.665 \pm 0.035$ & $0.6932 \pm 0.0117$ & $0.0498 \pm 0.0059$ & $204.03 \pm 6.86$ & $-0.2020 \pm 0.0160$ & $-0.0901 \pm 0.0250$ & $65.4^{+32.4}_{-30.0}$ & $85.9^{+17.7}_{-16.6}$ \\
HD 141399 d & $1.75 \pm 0.13$ & $1070.232 \pm 1.608$ & $2.109 \pm 0.036$ & $0.0297 \pm 0.0115$ & $285.87 \pm 27.00$ & $0.0398 \pm 0.0649$ & $-0.1472 \pm 0.0476$ & $113.4^{+6.0}_{-6.2}$ & $45.7^{+4.2}_{-3.7}$ \\
HD 141399 e & $1.48 \pm 0.17$ & $3335.375 \pm 44.486$ & $4.500 \pm 0.085$ & $0.0709 \pm 0.0478$ & $98.79 \pm 59.40$ & $-0.0225 \pm 0.1477$ & $0.1668 \pm 0.1440$ & $116.8^{+8.5}_{-8.8}$ & $28.8^{+4.4}_{-3.8}$ \\
HD 145675 b & $7.44 \pm 0.22$ & $1766.249 \pm 0.562$ & $2.828 \pm 0.041$ & $0.3675 \pm 0.0028$ & $23.31 \pm 0.52$ & $0.5567 \pm 0.0034$ & $0.2398 \pm 0.0049$ & $211.2^{+0.7}_{-0.6}$ & $139.6^{+0.4}_{-0.5}$ \\
HD 145675 c & $6.46 \pm 1.07$ & $14716.314 \pm 1508.850$ & $11.612 \pm 0.763$ & $0.3045 \pm 0.0204$ & $328.59 \pm 8.74$ & $0.4656 \pm 0.0444$ & $-0.2830 \pm 0.0752$ & $227.0^{+12.3}_{-10.3}$ & $133.8^{+7.5}_{-12.1}$ \\
HD 156279 b & $9.91 \pm 0.41$ & $133.400 \pm 0.004$ & $0.5040 \pm 0.0082$ & $0.6479 \pm 0.0007$ & $265.71 \pm 0.09$ & $-0.0603 \pm 0.0012$ & $-0.8027 \pm 0.0004$ & $301.5^{+6.1}_{-6.2}$ & $75.3^{+6.2}_{-5.3}$ \\
HD 156279 c & $10.75 \pm 0.40$ & $4706.955 \pm 21.177$ & $5.422 \pm 0.090$ & $0.2578 \pm 0.0042$ & $100.13 \pm 1.00$ & $-0.0893 \pm 0.0089$ & $0.4997 \pm 0.0040$ & $306.0^{+3.7}_{-3.7}$ & $60.8^{+1.8}_{-1.7}$ \\
HD 168443 b & $8.12 \pm 0.38$ & $58.112 \pm 0.000$ & $0.2976 \pm 0.0029$ & $0.5319 \pm 0.0006$ & $173.17 \pm 0.07$ & $-0.7242 \pm 0.0004$ & $0.0867 \pm 0.0009$ & $138.7^{+11.9}_{-10.9}$ & $87.3^{+14.4}_{-14.5}$ \\
HD 168443 c & $18.01 \pm 0.35$ & $1749.455 \pm 0.165$ & $2.880 \pm 0.028$ & $0.2115 \pm 0.0012$ & $65.02 \pm 0.29$ & $0.1942 \pm 0.0021$ & $0.4169 \pm 0.0016$ & $118.4^{+0.6}_{-0.6}$ & $80.1^{+0.7}_{-0.7}$ \\
HD 169830 b & $6.14 \pm 1.22$ & $225.839 \pm 0.050$ & $0.8134 \pm 0.0084$ & $0.3136 \pm 0.0100$ & $152.49 \pm 1.90$ & $-0.4964 \pm 0.0116$ & $0.2585 \pm 0.0171$ & $51.5^{+12.2}_{-14.0}$ & $151.6^{+4.8}_{-8.2}$ \\
HD 169830 c & $13.16 \pm 0.37$ & $1838.704 \pm 5.530$ & $3.292 \pm 0.035$ & $0.2568 \pm 0.0140$ & $323.95 \pm 5.10$ & $0.4081 \pm 0.0312$ & $-0.2967 \pm 0.0353$ & $142.4^{+2.7}_{-2.7}$ & $164.3^{+0.5}_{-0.5}$ \\
HD 183263 b & $4.78 \pm 0.33$ & $624.986 \pm 0.104$ & $1.507 \pm 0.020$ & $0.3781 \pm 0.0036$ & $233.17 \pm 0.64$ & $-0.3686 \pm 0.0059$ & $-0.4921 \pm 0.0046$ & $251.3^{+5.2}_{-5.1}$ & $51.5^{+4.9}_{-4.3}$ \\
HD 183263 c & $10.30 \pm 0.53$ & $5039.147 \pm 12.503$ & $6.061 \pm 0.079$ & $0.0538 \pm 0.0054$ & $292.82 \pm 4.72$ & $0.0894 \pm 0.0170$ & $-0.2129 \pm 0.0145$ & $253.9^{+4.3}_{-4.7}$ & $52.7^{+3.6}_{-3.1}$ \\
HD 37124 b & $0.776 \pm 0.157$ & $154.256 \pm 0.021$ & $0.5253 \pm 0.0031$ & $0.0402 \pm 0.0165$ & $152.45 \pm 25.06$ & $-0.1601 \pm 0.0577$ & $0.0831 \pm 0.0661$ & $245.4^{+64.4}_{-159.4}$ & $85.4^{+33.3}_{-30.9}$ \\
HD 37124 c & $0.938 \pm 0.193$ & $888.549 \pm 1.502$ & $1.688 \pm 0.010$ & $0.1390 \pm 0.0337$ & $26.29 \pm 14.54$ & $0.3213 \pm 0.0585$ & $0.1590 \pm 0.0837$ & $272.5^{+12.3}_{-11.1}$ & $42.7^{+10.7}_{-7.5}$ \\
HD 37124 d & $1.16 \pm 0.10$ & $1769.921 \pm 7.544$ & $2.672 \pm 0.018$ & $0.2143 \pm 0.0882$ & $319.63 \pm 48.34$ & $0.2563 \pm 0.2346$ & $-0.2144 \pm 0.2182$ & $259.0^{+9.0}_{-8.5}$ & $36.1^{+4.1}_{-3.7}$ \\
HD 82943 c & $5.11 \pm 0.42$ & $219.925 \pm 0.050$ & $0.7461 \pm 0.0105$ & $0.4257 \pm 0.0133$ & $112.08 \pm 3.01$ & $-0.2450 \pm 0.0328$ & $0.6037 \pm 0.0141$ & $328.8^{+4.0}_{-3.9}$ & $18.6^{+1.5}_{-1.3}$ \\
HD 82943 b & $4.10 \pm 0.24$ & $441.934 \pm 0.305$ & $1.188 \pm 0.017$ & $0.1563 \pm 0.0360$ & $112.07 \pm 16.33$ & $-0.1448 \pm 0.1039$ & $0.3488 \pm 0.0539$ & $334.3^{+3.3}_{-3.3}$ & $22.2^{+1.3}_{-1.2}$ \\
HD 92788 b & $4.46 \pm 0.44$ & $325.716 \pm 0.025$ & $0.9487 \pm 0.0129$ & $0.3620 \pm 0.0056$ & $280.92 \pm 1.09$ & $0.1140 \pm 0.0114$ & $-0.5906 \pm 0.0048$ & $38.1^{+6.3}_{-5.9}$ & $127.1^{+6.4}_{-9.0}$ \\
HD 92788 c & $3.73 \pm 0.36$ & $8014.871 \pm 240.848$ & $8.026 \pm 0.194$ & $0.2801 \pm 0.0320$ & $337.65 \pm 7.02$ & $0.4846 \pm 0.0314$ & $-0.2005 \pm 0.0638$ & $38.6^{+12.3}_{-11.6}$ & $127.6^{+6.9}_{-9.4}$ \\
GJ 317 b & $1.91 \pm 0.04$ & $695.607 \pm 0.570$ & $1.180 \pm 0.008$ & $0.1001 \pm 0.0137$ & $342.47 \pm 13.62$ & $0.2925 \pm 0.0313$ & $-0.0925 \pm 0.0705$ & $190.3^{+4.3}_{-4.1}$ & $76.4^{+3.2}_{-3.2}$ \\
GJ 317 c & $2.52 \pm 1.29$ & $10216.807 \pm 6033.775$ & $6.898 \pm 2.357$ & $0.2349 \pm 0.1183$ & $111.98 \pm 21.78$ & $-0.1513 \pm 0.1473$ & $0.4126 \pm 0.1416$ & $199.7^{+5.6}_{-6.0}$ & $86.3^{+18.0}_{-16.6}$ \\
GJ 876 d$^a$ & $0.018 \pm 0.001$ & $1.938 \pm 0.000$ & $0.0218 \pm 0.0001$ & $0.1037 \pm 0.0421$ & $190.41 \pm 25.41$ & $-0.2810 \pm 0.0760$ & $-0.0482 \pm 0.1288$ & $184.4^{+94.6}_{-62.9}$ & \ldots \\
GJ 876 c & $0.832 \pm 0.020$ & $30.106 \pm 0.008$ & $0.1358 \pm 0.0008$ & $0.2581 \pm 0.0019$ & $48.41 \pm 1.32$ & $0.3372 \pm 0.0090$ & $0.3799 \pm 0.0076$ & $151.6^{+12.6}_{-9.6}$ & $53.1^{+1.1}_{-1.1}$ \\
GJ 876 b & $2.68 \pm 0.06$ & $61.102 \pm 0.007$ & $0.2176 \pm 0.0013$ & $0.0331 \pm 0.0012$ & $53.95 \pm 3.38$ & $0.1068 \pm 0.0084$ & $0.1468 \pm 0.0075$ & $151.8^{+12.6}_{-9.7}$ & $52.4^{+1.0}_{-0.9}$ \\
GJ 876 e & $0.046 \pm 0.005$ & $123.865 \pm 0.586$ & $0.3486 \pm 0.0024$ & $0.0529 \pm 0.0203$ & $259.96 \pm 21.35$ & $-0.0269 \pm 0.0766$ & $-0.2084 \pm 0.0532$ & $158.6^{+15.5}_{-16.7}$ & $52.7^{+3.2}_{-4.2}$ \\
HIP 109388 b & $1.13 \pm 0.05$ & $1933.993 \pm 9.078$ & $2.404 \pm 0.016$ & $0.0360 \pm 0.0228$ & $23.68 \pm 46.89$ & $0.1263 \pm 0.0954$ & $0.0512 \pm 0.0915$ & $142.5^{+3.7}_{-3.6}$ & $125.6^{+3.7}_{-4.3}$ \\
HIP 109388 c & $1.05 \pm 0.09$ & $5797.259 \pm 108.499$ & $4.997 \pm 0.068$ & $0.0618 \pm 0.0366$ & $178.21 \pm 45.21$ & $-0.1866 \pm 0.1086$ & $0.0116 \pm 0.1226$ & $179.1^{+17.9}_{-17.5}$ & $94.3^{+20.9}_{-20.6}$ \\
\enddata
\tablenotetext{a}{Reported as $m\sin i_\text{orb}$ -- this planet has mass too low to be astrometrically, so $i_\mathrm{orb}$ is not independently constrained. For this reason, it is also not present in Figure \ref{fig:3d_orbits}.}
\end{deluxetable*}

\newpage

\bibliography{main}{}

@ARTICLE{Montet2014,
       author = {{Montet}, Benjamin T. and {Crepp}, Justin R. and {Johnson}, John Asher and {Howard}, Andrew W. and {Marcy}, Geoffrey W.},
        title = "{The TRENDS High-contrast Imaging Survey. IV. The Occurrence Rate of Giant Planets around M Dwarfs}",
      journal = {\apj},
         year = 2014,
        month = jan,
       volume = {781},
       number = {1},
          eid = {28},
        pages = {28},
          doi = {10.1088/0004-637X/781/1/28},
archivePrefix = {arXiv},
       eprint = {1307.5849},
 primaryClass = {astro-ph.EP},
       adsurl = {https://scixplorer.org/abs/2014ApJ...781...28M}
}

@ARTICLE{Butler2006,
       author = {{Butler}, R. Paul and {Johnson}, John Asher and {Marcy}, Geoffrey W. and {Wright}, Jason T. and {Vogt}, Steven S. and {Fischer}, Debra A.},
        title = "{A Long-Period Jupiter-Mass Planet Orbiting the Nearby M Dwarf GJ 849}",
      journal = {\pasp},
         year = 2006,
        month = dec,
       volume = {118},
       number = {850},
        pages = {1685-1689},
          doi = {10.1086/510500},
archivePrefix = {arXiv},
       eprint = {astro-ph/0610179},
 primaryClass = {astro-ph},
       adsurl = {https://scixplorer.org/abs/2006PASP..118.1685B}
}

@ARTICLE{Kennedy2013,
       author = {{Kennedy}, G.~M. and {Wyatt}, M.~C. and {Bryden}, G. and {Wittenmyer}, R. and {Sibthorpe}, B.},
        title = "{Star-planet-debris disc alignment in the HD 82943 system: is planetary system coplanarity actually the norm?}",
      journal = {\mnras},
         year = 2013,
        month = nov,
       volume = {436},
       number = {1},
        pages = {898-903},
          doi = {10.1093/mnras/stt1657},
archivePrefix = {arXiv},
       eprint = {1309.1466},
 primaryClass = {astro-ph.EP},
       adsurl = {https://scixplorer.org/abs/2013MNRAS.436..898K}
}

@ARTICLE{Tan2013,
       author = {{Tan}, Xianyu and {Payne}, Matthew J. and {Lee}, Man Hoi and {Ford}, Eric B. and {Howard}, Andrew W. and {Johnson}, John. A. and {Marcy}, Geoff W. and {Wright}, Jason T.},
        title = "{Characterizing the Orbital and Dynamical State of the HD 82943 Planetary System with Keck Radial Velocity Data}",
      journal = {\apj},
         year = 2013,
        month = nov,
       volume = {777},
       number = {2},
          eid = {101},
        pages = {101},
          doi = {10.1088/0004-637X/777/2/101},
archivePrefix = {arXiv},
       eprint = {1306.0687},
 primaryClass = {astro-ph.EP},
       adsurl = {https://scixplorer.org/abs/2013ApJ...777..101T}
}

@ARTICLE{Wright2009,
       author = {{Wright}, J.~T. and {Upadhyay}, S. and {Marcy}, G.~W. and {Fischer}, D.~A. and {Ford}, Eric B. and {Johnson}, John Asher},
        title = "{Ten New and Updated Multiplanet Systems and a Survey of Exoplanetary Systems}",
      journal = {\apj},
         year = 2009,
        month = mar,
       volume = {693},
       number = {2},
        pages = {1084-1099},
          doi = {10.1088/0004-637X/693/2/1084},
archivePrefix = {arXiv},
       eprint = {0812.1582},
 primaryClass = {astro-ph},
       adsurl = {https://scixplorer.org/abs/2009ApJ...693.1084W}
}

@ARTICLE{Marcy2005,
       author = {{Marcy}, Geoffrey W. and {Butler}, R. Paul and {Vogt}, Steven S. and {Fischer}, Debra A. and {Henry}, Gregory W. and {Laughlin}, Greg and {Wright}, Jason T. and {Johnson}, John A.},
        title = "{Five New Extrasolar Planets}",
      journal = {\apj},
         year = 2005,
        month = jan,
       volume = {619},
       number = {1},
        pages = {570-584},
          doi = {10.1086/426384},
       adsurl = {https://scixplorer.org/abs/2005ApJ...619..570M}
}

@ARTICLE{Libert2009,
       author = {{Libert}, A.-S. and {Tsiganis}, K.},
        title = "{Kozai resonance in extrasolar systems}",
      journal = {\aap},
         year = 2009,
        month = jan,
       volume = {493},
       number = {2},
        pages = {677-686},
          doi = {10.1051/0004-6361:200810843},
       adsurl = {https://scixplorer.org/abs/2009A&A...493..677L}
}

@ARTICLE{Philipot2023,
       author = {{Philipot}, F. and {Lagrange}, A.-M. and {Kiefer}, F. and {Rubini}, P. and {Delorme}, P. and {Chomez}, A.},
        title = "{A multi-technique approach to identifying and/or constraining radial-velocity substellar companions}",
      journal = {\aap},
         year = 2023,
        month = oct,
       volume = {678},
          eid = {A107},
        pages = {A107},
          doi = {10.1051/0004-6361/202346612},
archivePrefix = {arXiv},
       eprint = {2308.05417},
 primaryClass = {astro-ph.EP},
       adsurl = {https://scixplorer.org/abs/2023A&A...678A.107P}
}

@ARTICLE{Mayor2004,
       author = {{Mayor}, M. and {Udry}, S. and {Naef}, D. and {Pepe}, F. and {Queloz}, D. and {Santos}, N.~C. and {Burnet}, M.},
        title = "{The CORALIE survey for southern extra-solar planets. XII. Orbital solutions for 16 extra-solar planets discovered with CORALIE}",
      journal = {\aap},
         year = 2004,
        month = feb,
       volume = {415},
        pages = {391-402},
          doi = {10.1051/0004-6361:20034250},
archivePrefix = {arXiv},
       eprint = {astro-ph/0310316},
 primaryClass = {astro-ph},
       adsurl = {https://scixplorer.org/abs/2004A&A...415..391M}
}

@ARTICLE{Naef2001,
       author = {{Naef}, D. and {Mayor}, M. and {Pepe}, F. and {Queloz}, D. and {Santos}, N.~C. and {Udry}, S. and {Burnet}, M.},
        title = "{The CORALIE survey for southern extrasolar planets. V. 3 new extrasolar planets}",
      journal = {\aap},
         year = 2001,
        month = aug,
       volume = {375},
        pages = {205-218},
          doi = {10.1051/0004-6361:20010841},
archivePrefix = {arXiv},
       eprint = {astro-ph/0106255},
 primaryClass = {astro-ph},
       adsurl = {https://scixplorer.org/abs/2001A&A...375..205N}
}

@ARTICLE{Reffert2011,
       author = {{Reffert}, S. and {Quirrenbach}, A.},
        title = "{Mass constraints on substellar companion candidates from the re-reduced Hipparcos intermediate astrometric data: nine confirmed planets and two confirmed brown dwarfs}",
      journal = {\aap},
         year = 2011,
        month = mar,
       volume = {527},
          eid = {A140},
        pages = {A140},
          doi = {10.1051/0004-6361/201015861},
archivePrefix = {arXiv},
       eprint = {1101.2227},
 primaryClass = {astro-ph.EP},
       adsurl = {https://scixplorer.org/abs/2011A&A...527A.140R}
}

@ARTICLE{Marcy2001_168443,
       author = {{Marcy}, Geoffrey W. and {Butler}, R. Paul and {Vogt}, Steven S. and {Liu}, Michael C. and {Laughlin}, Gregory and {Apps}, Kevin and {Graham}, J.~R. and {Lloyd}, J. and {Luhman}, Kevin L. and {Jayawardhana}, Ray},
        title = "{Two Substellar Companions Orbiting HD 168443}",
      journal = {\apj},
         year = 2001,
        month = jul,
       volume = {555},
       number = {1},
        pages = {418-425},
          doi = {10.1086/321445},
       adsurl = {https://scixplorer.org/abs/2001ApJ...555..418M}
}

@ARTICLE{Marcy1999,
       author = {{Marcy}, Geoffrey W. and {Butler}, R. Paul and {Vogt}, Steven S. and {Fischer}, Debra and {Liu}, Michael C.},
        title = "{Two New Candidate Planets in Eccentric Orbits}",
      journal = {\apj},
         year = 1999,
        month = jul,
       volume = {520},
       number = {1},
        pages = {239-247},
          doi = {10.1086/307451},
archivePrefix = {arXiv},
       eprint = {astro-ph/9904275},
 primaryClass = {astro-ph},
       adsurl = {https://scixplorer.org/abs/1999ApJ...520..239M}
}

@ARTICLE{Diaz2012,
       author = {{D{\'\i}az}, R.~F. and {Santerne}, A. and {Sahlmann}, J. and {H{\'e}brard}, G. and {Eggenberger}, A. and {Santos}, N.~C. and {Moutou}, C. and {Arnold}, L. and {Boisse}, I. and {Bonfils}, X. and et al.},
        title = "{The SOPHIE search for northern extrasolar planets. IV. Massive companions in the planet-brown dwarf boundary}",
      journal = {\aap},
         year = 2012,
        month = feb,
       volume = {538},
          eid = {A113},
        pages = {A113},
          doi = {10.1051/0004-6361/201117935},
archivePrefix = {arXiv},
       eprint = {1111.1168},
 primaryClass = {astro-ph.EP},
       adsurl = {https://scixplorer.org/abs/2012A&A...538A.113D}
}

@ARTICLE{Bryan2016,
       author = {{Bryan}, Marta L. and {Knutson}, Heather A. and {Howard}, Andrew W. and {Ngo}, Henry and {Batygin}, Konstantin and {Crepp}, Justin R. and {Fulton}, B.~J. and {Hinkley}, Sasha and {Isaacson}, Howard and {Johnson}, John A. and et al.},
        title = "{Statistics of Long Period Gas Giant Planets in Known Planetary Systems}",
      journal = {\apj},
         year = 2016,
        month = apr,
       volume = {821},
       number = {2},
          eid = {89},
        pages = {89},
          doi = {10.3847/0004-637X/821/2/89},
archivePrefix = {arXiv},
       eprint = {1601.07595},
 primaryClass = {astro-ph.EP},
       adsurl = {https://scixplorer.org/abs/2016ApJ...821...89B}
}

@ARTICLE{BardalezGagliuffi2021,
       author = {{Bardalez Gagliuffi}, Daniella C. and {Faherty}, Jacqueline K. and {Li}, Yiting and {Brandt}, Timothy D. and {Williams}, Lauryn and {Brandt}, G. Mirek and {Gelino}, Christopher R.},
        title = "{14 Her: A Likely Case of Planet-Planet Scattering}",
      journal = {\apjl},
         year = 2021,
        month = dec,
       volume = {922},
       number = {2},
          eid = {L43},
        pages = {L43},
          doi = {10.3847/2041-8213/ac382c},
archivePrefix = {arXiv},
       eprint = {2111.06004},
 primaryClass = {astro-ph.EP},
       adsurl = {https://scixplorer.org/abs/2021ApJ...922L..43B}
}

@ARTICLE{Benedict2023,
       author = {{Benedict}, G.~F. and {McArthur}, B.~E. and {Nelan}, E.~P. and {Bean}, J.~L.},
        title = "{The 14 Her Planetary System: Companion Masses and Architecture from Radial Velocities and Astrometry}",
      journal = {\aj},
         year = 2023,
        month = jul,
       volume = {166},
       number = {1},
          eid = {27},
        pages = {27},
          doi = {10.3847/1538-3881/acd93a},
archivePrefix = {arXiv},
       eprint = {2305.11753},
 primaryClass = {astro-ph.EP},
       adsurl = {https://scixplorer.org/abs/2023AJ....166...27B}
}

@ARTICLE{Kane2023,
       author = {{Kane}, Stephen R.},
        title = "{Surrounded by Giants: Habitable Zone Stability Within the HD 141399 System}",
      journal = {\aj},
         year = 2023,
        month = nov,
       volume = {166},
       number = {5},
          eid = {187},
        pages = {187},
          doi = {10.3847/1538-3881/acfb01},
archivePrefix = {arXiv},
       eprint = {2310.00860},
 primaryClass = {astro-ph.EP},
       adsurl = {https://scixplorer.org/abs/2023AJ....166..187K}
}

@ARTICLE{Vogt2014star,
       author = {{Vogt}, Steven S. and {Butler}, R. Paul and {Rivera}, Eugenio J. and {Kibrick}, Robert and {Burt}, Jennifer and {Hanson}, Russell and {Meschiari}, Stefano and {Henry}, Gregory W. and {Laughlin}, Gregory},
        title = "{A Four-planet System Orbiting The K0V Star HD 141399}",
      journal = {\apj},
         year = 2014,
        month = jun,
       volume = {787},
       number = {2},
          eid = {97},
        pages = {97},
          doi = {10.1088/0004-637X/787/2/97},
archivePrefix = {arXiv},
       eprint = {1404.7462},
 primaryClass = {astro-ph.EP},
       adsurl = {https://scixplorer.org/abs/2014ApJ...787...97V}
}

@ARTICLE{Rein2015_128311,
       author = {{Rein}, H.},
        title = "{Reanalysis of radial velocity data from the resonant planetary system HD128311.}",
      journal = {\mnras},
         year = 2015,
        month = mar,
       volume = {448},
        pages = {L58-L61},
          doi = {10.1093/mnrasl/slu202},
archivePrefix = {arXiv},
       eprint = {1501.00980},
 primaryClass = {astro-ph.EP},
       adsurl = {https://scixplorer.org/abs/2015MNRAS.448L..58R}
}

@ARTICLE{McArthur2014,
       author = {{McArthur}, Barbara. E. and {Benedict}, G. Fritz and {Henry}, Gregory W. and {Hatzes}, Artie and {Cochran}, William D. and {Harrison}, Tom E. and {Johns-Krull}, Chris and {Nelan}, Ed},
        title = "{Astrometry, Radial Velocity, and Photometry: The HD 128311 System Remixed with Data from HST, HET, and APT}",
      journal = {\apj},
         year = 2014,
        month = nov,
       volume = {795},
       number = {1},
          eid = {41},
        pages = {41},
          doi = {10.1088/0004-637X/795/1/41},
       adsurl = {https://scixplorer.org/abs/2014ApJ...795...41M}
}

@ARTICLE{Butler2003,
       author = {{Butler}, R. Paul and {Marcy}, Geoffrey W. and {Vogt}, Steven S. and {Fischer}, Debra A. and {Henry}, Gregory W. and {Laughlin}, Gregory and {Wright}, Jason T.},
        title = "{Seven New Keck Planets Orbiting G and K Dwarfs}",
      journal = {\apj},
         year = 2003,
        month = jan,
       volume = {582},
       number = {1},
        pages = {455-466},
          doi = {10.1086/344570},
       adsurl = {https://scixplorer.org/abs/2003ApJ...582..455B}
}

@ARTICLE{Vogt2005,
       author = {{Vogt}, Steven S. and {Butler}, R. Paul and {Marcy}, Geoffrey W. and {Fischer}, Debra A. and {Henry}, Gregory W. and {Laughlin}, Greg and {Wright}, Jason T. and {Johnson}, John A.},
        title = "{Five New Multicomponent Planetary Systems}",
      journal = {\apj},
         year = 2005,
        month = oct,
       volume = {632},
       number = {1},
        pages = {638-658},
          doi = {10.1086/432901},
       adsurl = {https://scixplorer.org/abs/2005ApJ...632..638V}
}

@ARTICLE{Fischer2003,
       author = {{Fischer}, Debra A. and {Marcy}, Geoffrey W. and {Butler}, R. Paul and {Vogt}, Steven S. and {Henry}, Gregory W. and {Pourbaix}, Dimitri and {Walp}, Bernard and {Misch}, Anthony A. and {Wright}, Jason T.},
        title = "{A Planetary Companion to HD 40979 and Additional Planets Orbiting HD 12661 and HD 38529}",
      journal = {\apj},
         year = 2003,
        month = apr,
       volume = {586},
       number = {2},
        pages = {1394-1408},
          doi = {10.1086/367889},
       adsurl = {https://scixplorer.org/abs/2003ApJ...586.1394F}
}

@ARTICLE{Fischer2001,
       author = {{Fischer}, Debra A. and {Marcy}, Geoffrey W. and {Butler}, R. Paul and {Vogt}, Steven S. and {Frink}, Sabine and {Apps}, Kevin},
        title = "{Planetary Companions to HD 12661, HD 92788, and HD 38529 and Variations in Keplerian Residuals of Extrasolar Planets}",
      journal = {\apj},
         year = 2001,
        month = apr,
       volume = {551},
       number = {2},
        pages = {1107-1118},
          doi = {10.1086/320224},
       adsurl = {https://scixplorer.org/abs/2001ApJ...551.1107F}
}

@ARTICLE{Marcy2001_876,
       author = {{Marcy}, Geoffrey W. and {Butler}, R. Paul and {Fischer}, Debra and {Vogt}, Steven S. and {Lissauer}, Jack J. and {Rivera}, Eugenio J.},
        title = "{A Pair of Resonant Planets Orbiting GJ 876}",
      journal = {\apj},
         year = 2001,
        month = jul,
       volume = {556},
       number = {1},
        pages = {296-301},
          doi = {10.1086/321552},
       adsurl = {https://scixplorer.org/abs/2001ApJ...556..296M}
}

@ARTICLE{Marcy1998,
       author = {{Marcy}, Geoffrey W. and {Butler}, R. Paul and {Vogt}, Steven S. and {Fischer}, Debra and {Lissauer}, Jack J.},
        title = "{A Planetary Companion to a Nearby M4 Dwarf, Gliese 876}",
      journal = {\apjl},
         year = 1998,
        month = oct,
       volume = {505},
       number = {2},
        pages = {L147-L149},
          doi = {10.1086/311623},
archivePrefix = {arXiv},
       eprint = {astro-ph/9807307},
 primaryClass = {astro-ph},
       adsurl = {https://scixplorer.org/abs/1998ApJ...505L.147M}
}

@ARTICLE{Johnson2007,
       author = {{Johnson}, John Asher and {Butler}, R. Paul and {Marcy}, Geoffrey W. and {Fischer}, Debra A. and {Vogt}, Steven S. and {Wright}, Jason T. and {Peek}, Kathryn M.~G.},
        title = "{A New Planet around an M Dwarf: Revealing a Correlation between Exoplanets and Stellar Mass}",
      journal = {\apj},
         year = 2007,
        month = nov,
       volume = {670},
       number = {1},
        pages = {833-840},
          doi = {10.1086/521720},
archivePrefix = {arXiv},
       eprint = {0707.2409},
 primaryClass = {astro-ph},
       adsurl = {https://scixplorer.org/abs/2007ApJ...670..833J}
}

@ARTICLE{Lee2003,
       author = {{Lee}, Man Hoi and {Peale}, S.~J.},
        title = "{Secular Evolution of Hierarchical Planetary Systems}",
      journal = {\apj},
         year = 2003,
        month = aug,
       volume = {592},
       number = {2},
        pages = {1201-1216},
          doi = {10.1086/375857},
archivePrefix = {arXiv},
       eprint = {astro-ph/0304454},
 primaryClass = {astro-ph},
       adsurl = {https://scixplorer.org/abs/2003ApJ...592.1201L}
}

@ARTICLE{Bean2009,
       author = {{Bean}, J.~L. and {Seifahrt}, A.},
        title = "{The architecture of the GJ 876 planetary system. Masses and orbital coplanarity for planets b and c}",
      journal = {\aap},
         year = 2009,
        month = mar,
       volume = {496},
       number = {1},
        pages = {249-257},
          doi = {10.1051/0004-6361/200811280},
archivePrefix = {arXiv},
       eprint = {0901.3144},
 primaryClass = {astro-ph.EP},
       adsurl = {https://scixplorer.org/abs/2009A&A...496..249B}
}

@ARTICLE{Correia2010,
       author = {{Correia}, A.~C.~M. and {Couetdic}, J. and {Laskar}, J. and {Bonfils}, X. and {Mayor}, M. and {Bertaux}, J.-L. and {Bouchy}, F. and {Delfosse}, X. and {Forveille}, T. and {Lovis}, C. and et al.},
        title = "{The HARPS search for southern extra-solar planets. XIX. Characterization and dynamics of the GJ 876 planetary system}",
      journal = {\aap},
         year = 2010,
        month = feb,
       volume = {511},
          eid = {A21},
        pages = {A21},
          doi = {10.1051/0004-6361/200912700},
archivePrefix = {arXiv},
       eprint = {1001.4774},
 primaryClass = {astro-ph.EP},
       adsurl = {https://scixplorer.org/abs/2010A&A...511A..21C}
}

@article{GaiaCollaboration2026,
    author  = {{Gaia Collaboration} and Ségransan, D. and Delisle, J.-B. and Sahlmann, J. and Mazeh, T. and Holl, B. and Cantero Mitjans, C. and others},
    title   = {{Gaia Data Release 4. Exploring the brown-dwarf desert and the architectures of multiple systems from stellar companions down to giant planets}},
    journal = {Astronomy \& Astrophysics (accepted)},
    year    = {2026},
    month   = dec,
    doi     = {10.1051/0004-6361/202663449}
}

@ARTICLE{Xiao2025,
       author = {{Xiao}, Guang-Yao and {Feng}, Fabo},
        title = "{Updated Mutual Inclination Measurement for 14 Her b and c}",
      journal = {Research Notes of the American Astronomical Society},
         year = 2025,
        month = jul,
       volume = {9},
       number = {7},
          eid = {187},
        pages = {187},
          doi = {10.3847/2515-5172/adef49},
archivePrefix = {arXiv},
       eprint = {2506.13580},
 primaryClass = {astro-ph.EP},
       adsurl = {https://scixplorer.org/abs/2025RNAAS...9..187X}
}

@ARTICLE{BardalezGagliuffi2025,
       author = {{Bardalez Gagliuffi}, Daniella C. and {Balmer}, William O. and {Pueyo}, Laurent and {Brandt}, Timothy D. and {Giovinazzi}, Mark R. and {Millholland}, Sarah and {Black}, Brennen and {Lu}, Tiger and {Rice}, Malena and {Mang}, James and et al.},
        title = "{JWST Coronagraphic Images of 14 Her c: A Cold Giant Planet in a Dynamically Hot Multiplanet System}",
      journal = {\apjl},
         year = 2025,
        month = jul,
       volume = {988},
       number = {1},
          eid = {L18},
        pages = {L18},
          doi = {10.3847/2041-8213/ade30f},
archivePrefix = {arXiv},
       eprint = {2506.09201},
 primaryClass = {astro-ph.EP},
       adsurl = {https://scixplorer.org/abs/2025ApJ...988L..18B}
}

@ARTICLE{Lammers2026c,
       author = {{Lammers}, Caleb and {Winn}, Joshua N.},
        title = "{TTV-not-so-fast: Uniqueness and Degeneracy in Perturbing Planet Parameters}",
      journal = {\aj},
         year = 2026,
        month = jun,
       volume = {171},
       number = {6},
          eid = {345},
        pages = {345},
          doi = {10.3847/1538-3881/ae61a3},
archivePrefix = {arXiv},
       eprint = {2604.16297},
 primaryClass = {astro-ph.EP},
       adsurl = {https://scixplorer.org/abs/2026AJ....171..345L}
}

@ARTICLE{Dawson2014,
       author = {{Dawson}, Rebekah I. and {Johnson}, John Asher and {Fabrycky}, Daniel C. and {Foreman-Mackey}, Daniel and {Murray-Clay}, Ruth A. and {Buchhave}, Lars A. and {Cargile}, Phillip A. and {Clubb}, Kelsey I. and {Fulton}, Benjamin J. and {Hebb}, Leslie and et al.},
        title = "{Large Eccentricity, Low Mutual Inclination: The Three-dimensional Architecture of a Hierarchical System of Giant Planets}",
      journal = {\apj},
         year = 2014,
        month = aug,
       volume = {791},
       number = {2},
          eid = {89},
        pages = {89},
          doi = {10.1088/0004-637X/791/2/89},
archivePrefix = {arXiv},
       eprint = {1405.5229},
 primaryClass = {astro-ph.EP},
       adsurl = {https://scixplorer.org/abs/2014ApJ...791...89D}
}

@ARTICLE{Masuda2017,
       author = {{Masuda}, Kento},
        title = "{Eccentric Companions to Kepler-448b and Kepler-693b: Clues to the Formation of Warm Jupiters}",
      journal = {\aj},
         year = 2017,
        month = aug,
       volume = {154},
       number = {2},
          eid = {64},
        pages = {64},
          doi = {10.3847/1538-3881/aa7aeb},
archivePrefix = {arXiv},
       eprint = {1706.04990},
 primaryClass = {astro-ph.EP},
       adsurl = {https://scixplorer.org/abs/2017AJ....154...64M}
}

@ARTICLE{Brandt2018,
       author = {{Brandt}, Timothy D.},
        title = "{The Hipparcos-Gaia Catalog of Accelerations}",
      journal = {\apjs},
         year = 2018,
        month = dec,
       volume = {239},
       number = {2},
          eid = {31},
        pages = {31},
          doi = {10.3847/1538-4365/aaec06},
archivePrefix = {arXiv},
       eprint = {1811.07283},
 primaryClass = {astro-ph.SR},
       adsurl = {https://scixplorer.org/abs/2018ApJS..239...31B}
}

@ARTICLE{Masuda2020,
       author = {{Masuda}, Kento and {Winn}, Joshua N. and {Kawahara}, Hajime},
        title = "{Mutual Orbital Inclinations between Cold Jupiters and Inner Super-Earths}",
      journal = {\aj},
         year = 2020,
        month = feb,
       volume = {159},
       number = {2},
          eid = {38},
        pages = {38},
          doi = {10.3847/1538-3881/ab5c1d},
archivePrefix = {arXiv},
       eprint = {1912.00387},
 primaryClass = {astro-ph.EP},
       adsurl = {https://scixplorer.org/abs/2020AJ....159...38M}
}

@ARTICLE{Handley2026c,
       author = {{Handley}, Luke B. and {Howard}, Andrew W. and
                 {Sanghi}, Aniket and {Mawet}, Dimitri},
        title = "{CLS-Gaia. I. Expected Results from a Joint Analysis of Time Series Radial Velocities from the California Legacy Survey and Astrometry from Gaia-DR4}",
      journal = {arXiv e-prints},
         year = 2026,
          eid = {arXiv:2611.40217},
       archivePrefix = {arXiv},
        eprint = {2611.40217},
 primaryClass = {astro-ph.EP},
          url = {https://arxiv.org/abs/2611.40217}
}

@ARTICLE{Behmard2022,
       author = {{Behmard}, Aida and {Dai}, Fei and {Howard}, Andrew W.},
        title = "{Stellar Companions to TESS Objects of Interest: A Test of Planet-Companion Alignment}",
      journal = {\aj},
         year = 2022,
        month = apr,
       volume = {163},
       number = {4},
          eid = {160},
        pages = {160},
          doi = {10.3847/1538-3881/ac53a7},
archivePrefix = {arXiv},
       eprint = {2202.01798},
 primaryClass = {astro-ph.EP},
       adsurl = {https://scixplorer.org/abs/2022AJ....163..160B}
}

@ARTICLE{Ngo2016,
       author = {{Ngo}, Henry and {Knutson}, Heather A. and {Hinkley}, Sasha and {Bryan}, Marta and {Crepp}, Justin R. and {Batygin}, Konstantin and {Crossfield}, Ian and {Hansen}, Brad and {Howard}, Andrew W. and {Johnson}, John A. and et al.},
        title = "{Friends of Hot Jupiters. IV. Stellar Companions Beyond 50 au Might Facilitate Giant Planet Formation, but Most are Unlikely to Cause Kozai-Lidov Migration}",
      journal = {\apj},
         year = 2016,
        month = aug,
       volume = {827},
       number = {1},
          eid = {8},
        pages = {8},
          doi = {10.3847/0004-637X/827/1/8},
archivePrefix = {arXiv},
       eprint = {1606.07102},
 primaryClass = {astro-ph.EP},
       adsurl = {https://scixplorer.org/abs/2016ApJ...827....8N}
}

@ARTICLE{Ngo2015,
       author = {{Ngo}, Henry and {Knutson}, Heather A. and {Hinkley}, Sasha and {Crepp}, Justin R. and {Bechter}, Eric B. and {Batygin}, Konstantin and {Howard}, Andrew W. and {Johnson}, John A. and {Morton}, Timothy D. and {Muirhead}, Philip S.},
        title = "{Friends of Hot Jupiters. II. No Correspondence between Hot-jupiter Spin-Orbit Misalignment and the Incidence of Directly Imaged Stellar Companions}",
      journal = {\apj},
         year = 2015,
        month = feb,
       volume = {800},
       number = {2},
          eid = {138},
        pages = {138},
          doi = {10.1088/0004-637X/800/2/138},
archivePrefix = {arXiv},
       eprint = {1501.00013},
 primaryClass = {astro-ph.EP},
       adsurl = {https://scixplorer.org/abs/2015ApJ...800..138N}
}

@ARTICLE{Knutson2014,
       author = {{Knutson}, Heather A. and {Fulton}, Benjamin J. and {Montet}, Benjamin T. and {Kao}, Melodie and {Ngo}, Henry and {Howard}, Andrew W. and {Crepp}, Justin R. and {Hinkley}, Sasha and {Bakos}, Gaspar {\'A}. and {Batygin}, Konstantin and et al.},
        title = "{Friends of Hot Jupiters. I. A Radial Velocity Search for Massive, Long-period Companions to Close-in Gas Giant Planets}",
      journal = {\apj},
         year = 2014,
        month = apr,
       volume = {785},
       number = {2},
          eid = {126},
        pages = {126},
          doi = {10.1088/0004-637X/785/2/126},
archivePrefix = {arXiv},
       eprint = {1312.2954},
 primaryClass = {astro-ph.EP},
       adsurl = {https://scixplorer.org/abs/2014ApJ...785..126K}
}

@ARTICLE{Morgan2026c,
       author = {{Morgan}, Marvin and {Xuan}, Jerry W. and {Bowler}, Brendan P. and {Franson}, Kyle and {Liu}, Michael C. and {Batygin}, Konstantin and {Knutson}, Heather A. and {Benneke}, Bj{\"o}rn and {Cronin}, Julianne and {Finnerty}, Luke and et al.},
        title = "{Tracing the Influence of Distant companions on Exoplanetary Systems (TIDES). I. Highly Eccentric and Misaligned Binary Companions to Hot Jupiters}",
      journal = {\aj},
         year = 2026,
        month = dec,
       volume = {172},
       number = {6},
          eid = {318},
        pages = {318},
          doi = {10.3847/1538-3881/aeb2e3},
archivePrefix = {arXiv},
       eprint = {2610.17811},
 primaryClass = {astro-ph.EP},
       adsurl = {https://scixplorer.org/abs/2026AJ....172..318M}
}

@ARTICLE{Dupuy2022,
       author = {{Dupuy}, Trent J. and {Kraus}, Adam L. and {Kratter}, Kaitlin M. and {Rizzuto}, Aaron C. and {Mann}, Andrew W. and {Huber}, Daniel and {Ireland}, Michael J.},
        title = "{Orbital architectures of planet-hosting binaries - II. Low mutual inclinations between planetary and stellar orbits}",
      journal = {\mnras},
         year = 2022,
        month = may,
       volume = {512},
       number = {1},
        pages = {648-660},
          doi = {10.1093/mnras/stac306},
archivePrefix = {arXiv},
       eprint = {2202.00013},
 primaryClass = {astro-ph.EP},
       adsurl = {https://scixplorer.org/abs/2022MNRAS.512..648D}
}

@ARTICLE{Weldon2026,
       author = {{Weldon}, Grant C. and {Hansen}, Bradley M.~S. and {Naoz}, Smadar},
        title = "{Saving Doomed Planets: Mass Loss and Angular Momentum Return Boost Hot Jupiter Survival Rates}",
      journal = {\apj},
         year = 2026,
        month = apr,
       volume = {1001},
       number = {2},
          eid = {139},
        pages = {139},
          doi = {10.3847/1538-4357/ae548c},
archivePrefix = {arXiv},
       eprint = {2510.26882},
 primaryClass = {astro-ph.EP},
       adsurl = {https://scixplorer.org/abs/2026ApJ..1001..139W}
}

@ARTICLE{Shariat2026,
       author = {{Shariat}, Cheyanne and {El-Badry}, Kareem and {Wang}, Songhu and {Wang}, Xian-Yu and {Rice}, Malena and {Xuan}, Jerry W. and {Ciardi}, David R.},
        title = "{Stellar companions sculpt hot Jupiter formation and spin-orbit evolution}",
      journal = {arXiv e-prints},
         year = 2026,
        month = sep,
          eid = {arXiv:2609.19249},
        pages = {arXiv:2609.19249},
          doi = {10.48550/arXiv.2609.19249},
archivePrefix = {arXiv},
       eprint = {2609.19249},
 primaryClass = {astro-ph.EP},
       adsurl = {https://scixplorer.org/abs/2026arXiv260919249S}
}

@ARTICLE{Rice2024,
       author = {{Rice}, Malena and {Gerbig}, Konstantin and {Vanderburg}, Andrew},
        title = "{The Orbital Geometries and Stellar Obliquities of Exoplanet-hosting Multistar Systems}",
      journal = {\aj},
         year = 2024,
        month = mar,
       volume = {167},
       number = {3},
          eid = {126},
        pages = {126},
          doi = {10.3847/1538-3881/ad1bed},
archivePrefix = {arXiv},
       eprint = {2401.04173},
 primaryClass = {astro-ph.EP},
       adsurl = {https://scixplorer.org/abs/2024AJ....167..126R}
}

@ARTICLE{Christian2025,
       author = {{Christian}, Sam and {Vanderburg}, Andrew and {Becker}, Juliette and {Kraus}, Adam L. and {Pearce}, Logan and {Collins}, Karen A. and {Rice}, Malena and {Jensen}, Eric L.~N. and {Baker}, David and {Bozza}, Valerio and et al.},
        title = "{Wide Binary Orbits Are Preferentially Aligned with the Orbits of Small Planets, but Probably Not Hot Jupiters}",
      journal = {\aj},
         year = 2025,
        month = jun,
       volume = {169},
       number = {6},
          eid = {308},
        pages = {308},
          doi = {10.3847/1538-3881/adc933},
archivePrefix = {arXiv},
       eprint = {2405.10379},
 primaryClass = {astro-ph.EP},
       adsurl = {https://scixplorer.org/abs/2025AJ....169..308C}
}

@ARTICLE{Christian2022,
       author = {{Christian}, Sam and {Vanderburg}, Andrew and {Becker}, Juliette and {Yahalomi}, Daniel A. and {Pearce}, Logan and {Zhou}, George and {Collins}, Karen A. and {Kraus}, Adam L. and {Stassun}, Keivan G. and {de Beurs}, Zoe and et al.},
        title = "{A Possible Alignment Between the Orbits of Planetary Systems and their Visual Binary Companions}",
      journal = {\aj},
         year = 2022,
        month = may,
       volume = {163},
       number = {5},
          eid = {207},
        pages = {207},
          doi = {10.3847/1538-3881/ac517f},
archivePrefix = {arXiv},
       eprint = {2202.00042},
 primaryClass = {astro-ph.EP},
       adsurl = {https://scixplorer.org/abs/2022AJ....163..207C}
}

@ARTICLE{Zhang2026b,
       author = {{Zhang}, Jingwen and {Millar-Blanchaer}, Maxwell A. and {Bowler}, Brendan P. and {Pearce}, Tim D. and {Morgan}, Marvin and {Thompson}, William and {Blakely}, Dori},
        title = "{Exoplanets are predominately aligned with exo-Kuiper Belts}",
      journal = {arXiv e-prints},
         year = 2026,
        month = nov,
          eid = {arXiv:2611.17423},
        pages = {arXiv:2611.17423},
          doi = {10.48550/arXiv.2611.17423},
archivePrefix = {arXiv},
       eprint = {2611.17423},
 primaryClass = {astro-ph.EP},
       adsurl = {https://scixplorer.org/abs/2026arXiv261117423Z}
}

@ARTICLE{Carter2010,
       author = {{Carter}, Joshua A. and {Winn}, Joshua N.},
        title = "{Empirical Constraints on the Oblateness of an Exoplanet}",
      journal = {\apj},
         year = 2010,
        month = feb,
       volume = {709},
       number = {2},
        pages = {1219-1229},
          doi = {10.1088/0004-637X/709/2/1219},
archivePrefix = {arXiv},
       eprint = {0912.1594},
 primaryClass = {astro-ph.EP},
       adsurl = {https://scixplorer.org/abs/2010ApJ...709.1219C}
}

@ARTICLE{Poon2024,
       author = {{Poon}, Michael and {Bryan}, Marta L. and {Rein}, Hanno and {Morley}, Caroline V. and {Mace}, Gregory and {Zhou}, Yifan and {Bowler}, Brendan P.},
        title = "{Leaning Sideways: VHS 1256{\ensuremath{-}}1257 b is a Super-Jupiter with a Uranus-like Obliquity}",
      journal = {\aj},
         year = 2024,
        month = dec,
       volume = {168},
       number = {6},
          eid = {270},
        pages = {270},
          doi = {10.3847/1538-3881/ad84e5},
archivePrefix = {arXiv},
       eprint = {2410.02672},
 primaryClass = {astro-ph.EP},
       adsurl = {https://scixplorer.org/abs/2024AJ....168..270P}
}

@ARTICLE{Bryan2020,
       author = {{Bryan}, Marta L. and {Chiang}, Eugene and {Bowler}, Brendan P. and {Morley}, Caroline V. and {Millholland}, Sarah and {Blunt}, Sarah and {Ashok}, Katelyn B. and {Nielsen}, Eric and {Ngo}, Henry and {Mawet}, Dimitri and et al.},
        title = "{Obliquity Constraints on an Extrasolar Planetary-mass Companion}",
      journal = {\aj},
         year = 2020,
        month = apr,
       volume = {159},
       number = {4},
          eid = {181},
        pages = {181},
          doi = {10.3847/1538-3881/ab76c6},
archivePrefix = {arXiv},
       eprint = {2002.11131},
 primaryClass = {astro-ph.EP},
       adsurl = {https://scixplorer.org/abs/2020AJ....159..181B}
}

@ARTICLE{Isaacson2024,
       author = {{Isaacson}, Howard and {Howard}, Andrew W. and {Fulton}, Benjamin and {Petigura}, Erik A. and {Weiss}, Lauren M. and {Kane}, Stephen R. and {Carter}, Brad and {Beard}, Corey and {Giacalone}, Steven and {Van Zandt}, Judah and et al.},
        title = "{The California Legacy Survey. V. Chromospheric Activity Cycles in Main-sequence Stars}",
      journal = {\apjs},
         year = 2024,
        month = oct,
       volume = {274},
       number = {2},
          eid = {35},
        pages = {35},
          doi = {10.3847/1538-4365/ad676c},
archivePrefix = {arXiv},
       eprint = {2406.17332},
 primaryClass = {astro-ph.SR},
       adsurl = {https://scixplorer.org/abs/2024ApJS..274...35I}
}

@ARTICLE{Butler1996,
       author = {{Butler}, R.~P. and {Marcy}, G.~W. and {Williams}, E. and {McCarthy}, C. and {Dosanjh}, P. and {Vogt}, S.~S.},
        title = "{Attaining Doppler Precision of 3 M s-1}",
      journal = {\pasp},
         year = 1996,
        month = jun,
       volume = {108},
        pages = {500},
          doi = {10.1086/133755},
       adsurl = {https://scixplorer.org/abs/1996PASP..108..500B}
}

@ARTICLE{Petigura2022,
       author = {{Petigura}, Erik and {Howard}, Andrew and {Bean}, Jacob and {Beichman}, Charles and {Fischer}, Debra and {Fulton}, BJ and {Isaacson}, Howard and {O'Meara}, John and {Jordan}, Carolyn and {Huber}, Daniel and et al.},
        title = "{Report on Community Cadence Observing to Maximize the Scientific Output of the Keck Planet Finder}",
      journal = {arXiv e-prints},
         year = 2022,
        month = jul,
          eid = {arXiv:2207.06523},
        pages = {arXiv:2207.06523},
          doi = {10.48550/arXiv.2207.06523},
archivePrefix = {arXiv},
       eprint = {2207.06523},
 primaryClass = {astro-ph.IM},
       adsurl = {https://scixplorer.org/abs/2022arXiv220706523P}
}

@ARTICLE{Lubin2026,
       author = {{Lubin}, Jack and {Petigura}, Erik A. and {Mi{\v{s}}i{\'c}}, Velibor V. and {Van Zandt}, Judah and {Handley}, Luke B.},
        title = "{AstroQ: Automated Scheduling of Cadenced Astronomical Observations}",
      journal = {\aj},
         year = 2026,
        month = feb,
       volume = {171},
       number = {2},
          eid = {85},
        pages = {85},
          doi = {10.3847/1538-3881/ae2a2e},
archivePrefix = {arXiv},
       eprint = {2506.08195},
 primaryClass = {astro-ph.IM},
       adsurl = {https://scixplorer.org/abs/2026AJ....171...85L}
}

@ARTICLE{Handley2024b,
       author = {{Handley}, Luke B. and {Petigura}, Erik A. and {Mi{\v{s}}i{\'c}}, Velibor V. and {Lubin}, Jack and {Isaacson}, Howard},
        title = "{Automated Scheduling of Doppler Exoplanet Observations at Keck Observatory}",
      journal = {\aj},
         year = 2024,
        month = mar,
       volume = {167},
       number = {3},
          eid = {122},
        pages = {122},
          doi = {10.3847/1538-3881/ad1ff7},
archivePrefix = {arXiv},
       eprint = {2402.17734},
 primaryClass = {astro-ph.IM},
       adsurl = {https://scixplorer.org/abs/2024AJ....167..122H}
}

@ARTICLE{Handley2024a,
       author = {{Handley}, Luke B. and {Petigura}, Erik A. and {Mi{\v{s}}i{\'c}}, Velibor V.},
        title = "{Solving the Traveling Telescope Problem with Mixed-integer Linear Programming}",
      journal = {\aj},
         year = 2024,
        month = jan,
       volume = {167},
       number = {1},
          eid = {33},
        pages = {33},
          doi = {10.3847/1538-3881/ad0dfb},
archivePrefix = {arXiv},
       eprint = {2310.18497},
 primaryClass = {astro-ph.IM},
       adsurl = {https://scixplorer.org/abs/2024AJ....167...33H}
}

@ARTICLE{Howard2010,
       author = {{Howard}, Andrew W. and {Johnson}, John Asher and {Marcy}, Geoffrey W. and {Fischer}, Debra A. and {Wright}, Jason T. and {Bernat}, David and {Henry}, Gregory W. and {Peek}, Kathryn M.~G. and {Isaacson}, Howard and {Apps}, Kevin and et al.},
        title = "{The California Planet Survey. I. Four New Giant Exoplanets}",
      journal = {\apj},
         year = 2010,
        month = oct,
       volume = {721},
       number = {2},
        pages = {1467-1481},
          doi = {10.1088/0004-637X/721/2/1467},
archivePrefix = {arXiv},
       eprint = {1003.3488},
 primaryClass = {astro-ph.EP},
       adsurl = {https://scixplorer.org/abs/2010ApJ...721.1467H}
}

@INPROCEEDINGS{Radovan2014,
       author = {{Radovan}, Matt V. and {Lanclos}, Kyle and {Holden}, Bradford P. and {Kibrick}, Robert I. and {Allen}, S.~L. and {Deich}, William T.~S. and {Rivera}, Eugenio and {Burt}, Jennifer and {Fulton}, Benjamin and {Butler}, Paul and et al.},
        title = "{The automated planet finder at Lick Observatory}",
    booktitle = {Ground-based and Airborne Telescopes V},
         year = 2014,
       editor = {{Stepp}, Larry M. and {Gilmozzi}, Roberto and {Hall}, Helen J.},
       series = {Society of Photo-Optical Instrumentation Engineers (SPIE) Conference Series},
       volume = {9145},
        month = jul,
          eid = {91452B},
        pages = {91452B},
          doi = {10.1117/12.2057310},
       adsurl = {https://scixplorer.org/abs/2014SPIE.9145E..2BR}
}

@ARTICLE{Fulton2018,
       author = {{Fulton}, Benjamin J. and {Petigura}, Erik A. and {Blunt}, Sarah and {Sinukoff}, Evan},
        title = "{RadVel: The Radial Velocity Modeling Toolkit}",
      journal = {\pasp},
         year = 2018,
        month = apr,
       volume = {130},
       number = {986},
        pages = {044504},
          doi = {10.1088/1538-3873/aaaaa8},
archivePrefix = {arXiv},
       eprint = {1801.01947},
 primaryClass = {astro-ph.IM},
       adsurl = {https://ui.adsabs.harvard.edu/abs/2018PASP..130d4504F}
}

@ARTICLE{Hurt2023,
       author = {{Hurt}, Spencer A. and {MacGregor}, Meredith A.},
        title = "{Evidence for Misalignment between Debris Disks and Their Host Stars}",
      journal = {\apj},
         year = 2023,
        month = sep,
       volume = {954},
       number = {1},
          eid = {10},
        pages = {10},
          doi = {10.3847/1538-4357/accf9d},
archivePrefix = {arXiv},
       eprint = {2304.07446},
 primaryClass = {astro-ph.EP},
       adsurl = {https://ui.adsabs.harvard.edu/abs/2023ApJ...954...10H}
}

@ARTICLE{Davies2019,
       author = {{Davies}, Claire L.},
        title = "{Star-disc (mis-)alignment in Rho Oph and Upper Sco: insights from spatially resolved disc systems with K2 rotation periods}",
      journal = {\mnras},
         year = 2019,
        month = apr,
       volume = {484},
       number = {2},
        pages = {1926-1935},
          doi = {10.1093/mnras/stz086},
archivePrefix = {arXiv},
       eprint = {1901.01929},
 primaryClass = {astro-ph.SR},
       adsurl = {https://ui.adsabs.harvard.edu/abs/2019MNRAS.484.1926D}
}

@ARTICLE{Fielding2015,
       author = {{Fielding}, Drummond B. and {McKee}, Christopher F. and {Socrates}, Aristotle and {Cunningham}, Andrew J. and {Klein}, Richard I.},
        title = "{The turbulent origin of spin-orbit misalignment in planetary systems}",
      journal = {\mnras},
         year = 2015,
        month = jul,
       volume = {450},
       number = {3},
        pages = {3306-3318},
          doi = {10.1093/mnras/stv836},
archivePrefix = {arXiv},
       eprint = {1409.5148},
 primaryClass = {astro-ph.EP},
       adsurl = {https://ui.adsabs.harvard.edu/abs/2015MNRAS.450.3306F}
}

@ARTICLE{Spalding2014,
       author = {{Spalding}, Christopher and {Batygin}, Konstantin},
        title = "{Early Excitation of Spin-Orbit Misalignments in Close-in Planetary Systems}",
      journal = {\apj},
         year = 2014,
        month = jul,
       volume = {790},
       number = {1},
          eid = {42},
        pages = {42},
          doi = {10.1088/0004-637X/790/1/42},
archivePrefix = {arXiv},
       eprint = {1406.4183},
 primaryClass = {astro-ph.EP},
       adsurl = {https://ui.adsabs.harvard.edu/abs/2014ApJ...790...42S}
}

@BOOK{Laplace1796,
       author = {{de Laplace}, Pierre Simon},
        title = "{Exposition du syst{\`e}me du monde}",
         year = 1796,
          doi = {10.3931/e-rara-497},
       adsurl = {https://ui.adsabs.harvard.edu/abs/1796edsd.book.....D}
}

@BOOK{Kant1755,
       author = {{Kant}, Immanuel},
        title = "{Allgemeine Naturgeschichte und Theorie des Himmels}",
         year = 1755,
       adsurl = {https://ui.adsabs.harvard.edu/abs/1755anth.book.....K}
}

@ARTICLE{Winn2010,
       author = {{Winn}, Joshua N. and {Fabrycky}, Daniel and {Albrecht}, Simon and {Johnson}, John Asher},
        title = "{Hot Stars with Hot Jupiters Have High Obliquities}",
      journal = {\apjl},
         year = 2010,
        month = aug,
       volume = {718},
       number = {2},
        pages = {L145-L149},
          doi = {10.1088/2041-8205/718/2/L145},
archivePrefix = {arXiv},
       eprint = {1006.4161},
 primaryClass = {astro-ph.EP},
       adsurl = {https://ui.adsabs.harvard.edu/abs/2010ApJ...718L.145W}
}

@ARTICLE{Yee2018,
       author = {{Yee}, Samuel W. and {Petigura}, Erik A. and {Fulton}, Benjamin J. and {Knutson}, Heather A. and {Batygin}, Konstantin and {Bakos}, G{\'a}sp{\'a}r {\'A}. and {Hartman}, Joel D. and {Hirsch}, Lea A. and {Howard}, Andrew W. and {Isaacson}, Howard and {Kosiarek}, Molly R. and {Sinukoff}, Evan and {Weiss}, Lauren M.},
        title = "{HAT-P-11: Discovery of a Second Planet and a Clue to Understanding Exoplanet Obliquities}",
      journal = {\aj},
         year = 2018,
        month = jun,
       volume = {155},
       number = {6},
          eid = {255},
        pages = {255},
          doi = {10.3847/1538-3881/aabfec},
archivePrefix = {arXiv},
       eprint = {1805.09352},
 primaryClass = {astro-ph.EP},
       adsurl = {https://ui.adsabs.harvard.edu/abs/2018AJ....155..255Y}
}

@ARTICLE{Xuan2020,
       author = {{Xuan}, Jerry W. and {Wyatt}, Mark C.},
        title = "{Evidence for a high mutual inclination between the cold Jupiter and transiting super Earth orbiting {\ensuremath{\pi}} Men}",
      journal = {\mnras},
         year = 2020,
        month = sep,
       volume = {497},
       number = {2},
        pages = {2096-2118},
          doi = {10.1093/mnras/staa2033},
archivePrefix = {arXiv},
       eprint = {2007.01871},
 primaryClass = {astro-ph.EP},
       adsurl = {https://ui.adsabs.harvard.edu/abs/2020MNRAS.497.2096X}
}

@ARTICLE{Piaulet2021,
       author = {{Piaulet}, Caroline and {Benneke}, Bj{\"o}rn and {Rubenzahl}, Ryan A. and {Howard}, Andrew W. and {Lee}, Eve J. and {Thorngren}, Daniel and {Angus}, Ruth and {Peterson}, Merrin and {Schlieder}, Joshua E. and {Werner}, Michael and {Kreidberg}, Laura and {Jaouni}, Tareq and {Crossfield}, Ian J.~M. and {Ciardi}, David R. and {Petigura}, Erik A. and {Livingston}, John and {Dressing}, Courtney D. and {Fulton}, Benjamin J. and {Beichman}, Charles and {Christiansen}, Jessie L. and {Gorjian}, Varoujan and {Hardegree-Ullman}, Kevin K. and {Krick}, Jessica and {Sinukoff}, Evan},
        title = "{WASP-107b's Density Is Even Lower: A Case Study for the Physics of Planetary Gas Envelope Accretion and Orbital Migration}",
      journal = {\aj},
         year = 2021,
        month = feb,
       volume = {161},
       number = {2},
          eid = {70},
        pages = {70},
          doi = {10.3847/1538-3881/abcd3c},
archivePrefix = {arXiv},
       eprint = {2011.13444},
 primaryClass = {astro-ph.EP},
       adsurl = {https://ui.adsabs.harvard.edu/abs/2021AJ....161...70P}
}

@ARTICLE{Rubenzahl2021,
       author = {{Rubenzahl}, Ryan A. and {Dai}, Fei and {Howard}, Andrew W. and {Chontos}, Ashley and {Giacalone}, Steven and {Lubin}, Jack and {Rosenthal}, Lee J. and {Isaacson}, Howard and {Batalha}, Natalie M. and {Crossfield}, Ian J.~M. and {Dressing}, Courtney and {Fulton}, Benjamin and {Huber}, Daniel and {Kane}, Stephen R. and {Petigura}, Erik A. and {Robertson}, Paul and {Roy}, Arpita and {Weiss}, Lauren M. and {Beard}, Corey and {Hill}, Michelle L. and {Mayo}, Andrew and {Mocnik}, Teo and {Murphy}, Joseph M. Akana and {Scarsdale}, Nicholas},
        title = "{The TESS-Keck Survey. IV. A Retrograde, Polar Orbit for the Ultra-low-density, Hot Super-Neptune WASP-107b}",
      journal = {\aj},
         year = 2021,
        month = mar,
       volume = {161},
       number = {3},
          eid = {119},
        pages = {119},
          doi = {10.3847/1538-3881/abd177},
archivePrefix = {arXiv},
       eprint = {2101.09371},
 primaryClass = {astro-ph.EP},
       adsurl = {https://ui.adsabs.harvard.edu/abs/2021AJ....161..119R}
}

@ARTICLE{Radzom2024,
       author = {{Radzom}, Brandon T. and {Dong}, Jiayin and {Rice}, Malena and {Wang}, Xian-Yu and {Yee}, Samuel W. and {Fairnington}, Tyler R. and {Petrovich}, Cristobal and {Wang}, Songhu},
        title = "{Evidence for Primordial Alignment: Insights from Stellar Obliquity Measurements for Compact Sub-Saturn Systems}",
      journal = {\aj},
         year = 2024,
        month = sep,
       volume = {168},
       number = {3},
          eid = {116},
        pages = {116},
          doi = {10.3847/1538-3881/ad61d8},
archivePrefix = {arXiv},
       eprint = {2404.06504},
 primaryClass = {astro-ph.EP},
       adsurl = {https://ui.adsabs.harvard.edu/abs/2024AJ....168..116R}
}

@ARTICLE{Polanski2025,
       author = {{Polanski}, Alex S. and {Crossfield}, Ian J.~M. and {Seifahrt}, Andreas and {Bean}, Jacob L. and {Brande}, Jonathan and {Collins}, Karen A. and {Coria}, David R. and {Fukui}, Akihiko and {Narita}, Norio and {St{\"u}rmer}, Julian and {Giacalone}, Steven and {Kasper}, David},
        title = "{An Aligned Sub-Neptune Revealed with MAROON-X and a Tendency Toward Alignment for Small Planets}",
      journal = {\aj},
         year = 2025,
        month = sep,
       volume = {170},
       number = {3},
          eid = {182},
        pages = {182},
          doi = {10.3847/1538-3881/adf070},
archivePrefix = {arXiv},
       eprint = {2507.04291},
 primaryClass = {astro-ph.EP},
       adsurl = {https://ui.adsabs.harvard.edu/abs/2025AJ....170..182P}
}

@ARTICLE{Handley2026,
       author = {{Handley}, Luke B. and {Howard}, Andrew W. and {Dai}, Fei and {Rubenzahl}, Ryan A. and {Giacalone}, Steven and {Isaacson}, Howard and {Ong}, J.~M. Joel and {Carmichael}, Theron W. and {Li}, Yaguang and {Lubin}, Jack and {Premnath}, Pranav H. and {Rogers}, Claire J. and {Nagarajan}, Pranav and {Gilbert}, Gregory J. and {Fulton}, Benjamin and {Gibson}, Steven R. and {Roy}, Arpita and {Edelstein}, Jerry and {Smith}, Christopher},
        title = "{The KPF SLOPE Survey: Small, Compact Multiplanet Systems Appear Spin-Orbit Aligned}",
      journal = {\apj},
         year = 2026,
        month = nov,
       volume = {1011},
       number = {1},
          eid = {42},
        pages = {42},
          doi = {10.3847/1538-4357/aea6ca},
archivePrefix = {arXiv},
       eprint = {2603.23713},
 primaryClass = {astro-ph.EP},
       adsurl = {https://ui.adsabs.harvard.edu/abs/2026ApJ..1011...42H}
}

@ARTICLE{Bourrier2025,
       author = {{Bourrier}, V. and {Steiner}, M. and {Castro-Gonz{\'a}lez}, A. and {Armstrong}, D.~J. and {Attia}, M. and {Gill}, S. and {Timmermans}, M. and {Fernandez}, J. and {Hawthorn}, F. and {Triaud}, A.~H.~M.~J. and {Murgas}, F. and {Palle}, E. and {Chakraborty}, H. and {Poppenhaeger}, K. and {Lendl}, M. and {Anderson}, D.~R. and {Bryant}, E.~M. and {Friden}, E. and {Seidel}, J.~V. and {Zapatero Osorio}, M.~R. and {Eeles-Nolle}, F. and {Lafarga}, M. and {Lockley}, I.~S. and {Serrano Bell}, J. and {Allart}, R. and {Meech}, A. and {Osborn}, A. and {D{\'\i}az}, R.~F. and {Fetzner Keniger}, M.~A. and {Frame}, G. and {Heitzmann}, A. and {Ringham}, A. and {Eggenberger}, P. and {Alibert}, Y. and {Almenara}, J.~M. and {Leleu}, A. and {Sousa}, S.~G. and {Mercier}, S.~J. and {Adibekyan}, V. and {Battley}, M.~P. and {Delgado Mena}, E. and {Dethier}, W. and {Egger}, J.~A. and {Barkaoui}, K. and {Bayliss}, D. and {Burdanov}, A.~Y. and {Ducrot}, E. and {Ghachoui}, M. and {Gillon}, M. and {G{\'o}mez Maqueo Chew}, Y. and {Jehin}, E. and {Pedersen}, P.~P. and {Pozuelos}, F.~J. and {Wheatley}, P.~J. and {Z{\'u}niga-Fern{\'a}ndez}, S. and {Carteret}, Y. and {Cegla}, H.~M. and {Correia}, A.~C.~M. and {Davis}, Y.~T. and {Doyle}, L. and {Ehrenreich}, D. and {Hara}, N.~C. and {Lavie}, B. and {Lillo-Box}, J. and {Lovis}, C. and {Petit}, A.~C. and {Santos}, N.~C. and {Scott}, M.~G. and {Venturini}, J. and {Ahrer}, E.-M. and {Aigrain}, S. and {Barros}, S.~C.~C. and {Gillen}, E. and {Luo}, X. and {Mordasini}, C. and {Al Moulla}, K. and {Pepe}, F. and {Pietrow}, A.~G.~M.},
        title = "{ATREIDES: I. Embarking on a trek across the exo-Neptunian landscape with the TOI-421 system}",
      journal = {\aap},
         year = 2025,
        month = sep,
       volume = {701},
          eid = {A190},
        pages = {A190},
          doi = {10.1051/0004-6361/202554856},
archivePrefix = {arXiv},
       eprint = {2509.15746},
 primaryClass = {astro-ph.EP},
       adsurl = {https://ui.adsabs.harvard.edu/abs/2025A&A...701A.190B}
}

@ARTICLE{EspinozaRetamal2024,
       author = {{Espinoza-Retamal}, Juan I. and {Stef{\'a}nsson}, Gu{\dj}mundur and {Petrovich}, Cristobal and {Brahm}, Rafael and {Jord{\'a}n}, Andr{\'e}s and {Sedaghati}, Elyar and {Lucero}, Jennifer P. and {Tala Pinto}, Marcelo and {Mu{\~n}oz}, Diego J. and {Boyle}, Gavin and {Leiva}, Rodrigo and {Suc}, Vincent},
        title = "{HATS-38 b and WASP-139 b Join a Growing Group of Hot Neptunes on Polar Orbits}",
      journal = {\aj},
         year = 2024,
        month = oct,
       volume = {168},
       number = {4},
          eid = {185},
        pages = {185},
          doi = {10.3847/1538-3881/ad70b8},
archivePrefix = {arXiv},
       eprint = {2406.18631},
 primaryClass = {astro-ph.EP},
       adsurl = {https://ui.adsabs.harvard.edu/abs/2024AJ....168..185E}
}

@ARTICLE{Wang2026c,
       author = {{Wang}, Xian-Yu and {Wang}, Songhu},
        title = "{Warm Sub-Saturns Orbiting Single Stars are Spin-Orbit Aligned}",
      journal = {\apjl},
         year = 2026,
        month = sep,
       volume = {1008},
       number = {1},
          eid = {L32},
        pages = {L32},
          doi = {10.3847/2041-8213/ae9164},
archivePrefix = {arXiv},
       eprint = {2607.29558},
 primaryClass = {astro-ph.EP},
       adsurl = {https://ui.adsabs.harvard.edu/abs/2026ApJ..1008L..32W}
}

@ARTICLE{Wang2026a,
       author = {{Wang}, Xian-Yu and {Wang}, Songhu and {Ong}, J.~M. Joel},
        title = "{Unified Kraft Break at \raisebox{-0.5ex}\textasciitilde6500 K: A Newly Identified Single-star Obliquity Transition Matches the Classical Rotation Break}",
      journal = {\apjl},
         year = 2026,
        month = jan,
       volume = {996},
       number = {1},
          eid = {L7},
        pages = {L7},
          doi = {10.3847/2041-8213/ae21c5},
archivePrefix = {arXiv},
       eprint = {2511.15610},
 primaryClass = {astro-ph.EP},
       adsurl = {https://ui.adsabs.harvard.edu/abs/2026ApJ...996L...7W}
}

@ARTICLE{Wang2026b,
       author = {{Wang}, Xian-Yu and {Wang}, Songhu and {Batygin}, Konstantin},
        title = "{Distinct e-{\ensuremath{\lambda}} Trends in Three Gas-giant Mass Regimes}",
      journal = {\apjl},
         year = 2026,
        month = sep,
       volume = {1008},
       number = {1},
          eid = {L29},
        pages = {L29},
          doi = {10.3847/2041-8213/ae907d},
archivePrefix = {arXiv},
       eprint = {2605.28719},
 primaryClass = {astro-ph.EP},
       adsurl = {https://ui.adsabs.harvard.edu/abs/2026ApJ..1008L..29W}
}

@ARTICLE{Batygin2012,
       author = {{Batygin}, Konstantin},
        title = "{A primordial origin for misalignments between stellar spin axes and planetary orbits}",
      journal = {\nat},
         year = 2012,
        month = nov,
       volume = {491},
       number = {7424},
        pages = {418-420},
          doi = {10.1038/nature11560},
       adsurl = {https://ui.adsabs.harvard.edu/abs/2012Natur.491..418B}
}

@ARTICLE{Bate2010,
       author = {{Bate}, M.~R. and {Lodato}, G. and {Pringle}, J.~E.},
        title = "{Chaotic star formation and the alignment of stellar rotation with disc and planetary orbital axes}",
      journal = {\mnras},
         year = 2010,
        month = jan,
       volume = {401},
       number = {3},
        pages = {1505-1513},
          doi = {10.1111/j.1365-2966.2009.15773.x},
archivePrefix = {arXiv},
       eprint = {0909.4255},
 primaryClass = {astro-ph.SR},
       adsurl = {https://ui.adsabs.harvard.edu/abs/2010MNRAS.401.1505B}
}

@ARTICLE{Winn2005,
       author = {{Winn}, Joshua N. and {Noyes}, Robert W. and {Holman}, Matthew J. and {Charbonneau}, David and {Ohta}, Yasuhiro and {Taruya}, Atsushi and {Suto}, Yasushi and {Narita}, Norio and {Turner}, Edwin L. and {Johnson}, John A. and {Marcy}, Geoffrey W. and {Butler}, R. Paul and {Vogt}, Steven S.},
        title = "{Measurement of Spin-Orbit Alignment in an Extrasolar Planetary System}",
      journal = {\apj},
         year = 2005,
        month = oct,
       volume = {631},
       number = {2},
        pages = {1215-1226},
          doi = {10.1086/432571},
archivePrefix = {arXiv},
       eprint = {astro-ph/0504555},
 primaryClass = {astro-ph},
       adsurl = {https://ui.adsabs.harvard.edu/abs/2005ApJ...631.1215W}
}

@ARTICLE{Bundy2000,
       author = {{Bundy}, Kevin A. and {Marcy}, Geoffrey W.},
        title = "{A Search for Transit Effects in Spectra of 51 Pegasi and HD 209458}",
      journal = {\pasp},
         year = 2000,
        month = nov,
       volume = {112},
       number = {777},
        pages = {1421-1425},
          doi = {10.1086/317706},
       adsurl = {https://ui.adsabs.harvard.edu/abs/2000PASP..112.1421B}
}

@ARTICLE{Queloz2000,
       author = {{Queloz}, D. and {Eggenberger}, A. and {Mayor}, M. and {Perrier}, C. and {Beuzit}, J.~L. and {Naef}, D. and {Sivan}, J.~P. and {Udry}, S.},
        title = "{Detection of a spectroscopic transit by the planet orbiting the star HD209458}",
      journal = {\aap},
         year = 2000,
        month = jul,
       volume = {359},
        pages = {L13-L17},
          doi = {10.48550/arXiv.astro-ph/0006213},
archivePrefix = {arXiv},
       eprint = {astro-ph/0006213},
 primaryClass = {astro-ph},
       adsurl = {https://ui.adsabs.harvard.edu/abs/2000A&A...359L..13Q}
}

@ARTICLE{Beauge2012,
       author = {{Beaug{\'e}}, C. and {Nesvorn{\'y}}, D.},
        title = "{Multiple-planet Scattering and the Origin of Hot Jupiters}",
      journal = {\apj},
         year = 2012,
        month = jun,
       volume = {751},
       number = {2},
          eid = {119},
        pages = {119},
          doi = {10.1088/0004-637X/751/2/119},
archivePrefix = {arXiv},
       eprint = {1110.4392},
 primaryClass = {astro-ph.EP},
       adsurl = {https://ui.adsabs.harvard.edu/abs/2012ApJ...751..119B}
}

@ARTICLE{Wright2012,
       author = {{Wright}, J.~T. and {Marcy}, G.~W. and {Howard}, A.~W. and {Johnson}, John Asher and {Morton}, T.~D. and {Fischer}, D.~A.},
        title = "{The Frequency of Hot Jupiters Orbiting nearby Solar-type Stars}",
      journal = {\apj},
         year = 2012,
        month = jul,
       volume = {753},
       number = {2},
          eid = {160},
        pages = {160},
          doi = {10.1088/0004-637X/753/2/160},
archivePrefix = {arXiv},
       eprint = {1205.2273},
 primaryClass = {astro-ph.EP},
       adsurl = {https://ui.adsabs.harvard.edu/abs/2012ApJ...753..160W}
}

@ARTICLE{Wittenmyer2020,
       author = {{Wittenmyer}, Robert A. and {Wang}, Songhu and {Horner}, Jonathan and {Butler}, R.~P. and {Tinney}, C.~G. and {Carter}, B.~D. and {Wright}, D.~J. and {Jones}, H.~R.~A. and {Bailey}, J. and {O'Toole}, S.~J. and {Johns}, Daniel},
        title = "{Cool Jupiters greatly outnumber their toasty siblings: occurrence rates from the Anglo-Australian Planet Search}",
      journal = {\mnras},
         year = 2020,
        month = feb,
       volume = {492},
       number = {1},
        pages = {377-383},
          doi = {10.1093/mnras/stz3436},
archivePrefix = {arXiv},
       eprint = {1912.01821},
 primaryClass = {astro-ph.EP},
       adsurl = {https://ui.adsabs.harvard.edu/abs/2020MNRAS.492..377W}
}

@ARTICLE{Kruijer2017,
       author = {{Kruijer}, Thomas S. and {Burkhardt}, Christoph and {Budde}, Gerrit and {Kleine}, Thorsten},
        title = "{Age of Jupiter inferred from the distinct genetics and formation times of meteorites}",
      journal = {Proceedings of the National Academy of Science},
         year = 2017,
        month = jun,
       volume = {114},
       number = {26},
        pages = {6712-6716},
          doi = {10.1073/pnas.1704461114},
       adsurl = {https://ui.adsabs.harvard.edu/abs/2017PNAS..114.6712K}
}

@ARTICLE{Walsh2011,
       author = {{Walsh}, Kevin J. and {Morbidelli}, Alessandro and {Raymond}, Sean N. and {O'Brien}, David P. and {Mandell}, Avi M.},
        title = "{A low mass for Mars from Jupiter's early gas-driven migration}",
      journal = {\nat},
         year = 2011,
        month = jul,
       volume = {475},
       number = {7355},
        pages = {206-209},
          doi = {10.1038/nature10201},
archivePrefix = {arXiv},
       eprint = {1201.5177},
 primaryClass = {astro-ph.EP},
       adsurl = {https://ui.adsabs.harvard.edu/abs/2011Natur.475..206W}
}

@ARTICLE{Batygin2015,
       author = {{Batygin}, Konstantin and {Laughlin}, Greg},
        title = "{Jupiter's decisive role in the inner Solar System's early evolution}",
      journal = {Proceedings of the National Academy of Science},
         year = 2015,
        month = apr,
       volume = {112},
       number = {14},
        pages = {4214-4217},
          doi = {10.1073/pnas.1423252112},
archivePrefix = {arXiv},
       eprint = {1503.06945},
 primaryClass = {astro-ph.EP},
       adsurl = {https://ui.adsabs.harvard.edu/abs/2015PNAS..112.4214B}
}

@ARTICLE{Petrovich2016,
       author = {{Petrovich}, Cristobal and {Tremaine}, Scott},
        title = "{Warm Jupiters from Secular Planet-Planet Interactions}",
      journal = {\apj},
         year = 2016,
        month = oct,
       volume = {829},
       number = {2},
          eid = {132},
        pages = {132},
          doi = {10.3847/0004-637X/829/2/132},
archivePrefix = {arXiv},
       eprint = {1604.00010},
 primaryClass = {astro-ph.EP},
       adsurl = {https://ui.adsabs.harvard.edu/abs/2016ApJ...829..132P}
}

@ARTICLE{Zink2023,
       author = {{Zink}, Jon K. and {Howard}, Andrew W.},
        title = "{Hot Jupiters Have Giant Companions: Evidence for Coplanar High-eccentricity Migration}",
      journal = {\apjl},
         year = 2023,
        month = oct,
       volume = {956},
       number = {1},
          eid = {L29},
        pages = {L29},
          doi = {10.3847/2041-8213/acfdab},
archivePrefix = {arXiv},
       eprint = {2310.01567},
 primaryClass = {astro-ph.EP},
       adsurl = {https://ui.adsabs.harvard.edu/abs/2023ApJ...956L..29Z}
}

@ARTICLE{Petrovich2015,
       author = {{Petrovich}, Cristobal},
        title = "{Hot Jupiters from Coplanar High-eccentricity Migration}",
      journal = {\apj},
         year = 2015,
        month = may,
       volume = {805},
       number = {1},
          eid = {75},
        pages = {75},
          doi = {10.1088/0004-637X/805/1/75},
archivePrefix = {arXiv},
       eprint = {1409.8296},
 primaryClass = {astro-ph.EP},
       adsurl = {https://ui.adsabs.harvard.edu/abs/2015ApJ...805...75P}
}

@ARTICLE{Morgan2026,
       author = {{Morgan}, Marvin and {Bowler}, Brendan P. and {Tran}, Quang H.},
        title = "{Exploring Warm Jupiter Migration Pathways with Eccentricities. II. Correlations with Host Star Properties and Orbital Separation}",
      journal = {\aj},
         year = 2026,
        month = jan,
       volume = {171},
       number = {1},
          eid = {19},
        pages = {19},
          doi = {10.3847/1538-3881/ae0e16},
archivePrefix = {arXiv},
       eprint = {2510.02591},
 primaryClass = {astro-ph.EP},
       adsurl = {https://ui.adsabs.harvard.edu/abs/2026AJ....171...19M}
}

@ARTICLE{Dong2026,
       author = {{Dong}, Jiayin and {Lee}, Eve J. and {Kokubo}, Eiichiro and {Murray-Clay}, Ruth and {Gupta}, Arvind and {Turner}, Gavin},
        title = "{Planet─Planet Scattering Explains the Mass─Eccentricity Relation of Warm Jupiters}",
      journal = {\apjl},
         year = 2026,
        month = aug,
       volume = {1007},
       number = {2},
          eid = {L29},
        pages = {L29},
          doi = {10.3847/2041-8213/ae930e},
archivePrefix = {arXiv},
       eprint = {2603.22426},
 primaryClass = {astro-ph.EP},
       adsurl = {https://ui.adsabs.harvard.edu/abs/2026ApJ..1007L..29D}
}

@ARTICLE{Naoz2016,
       author = {{Naoz}, Smadar},
        title = "{The Eccentric Kozai-Lidov Effect and Its Applications}",
      journal = {\araa},
         year = 2016,
        month = sep,
       volume = {54},
        pages = {441-489},
          doi = {10.1146/annurev-astro-081915-023315},
archivePrefix = {arXiv},
       eprint = {1601.07175},
 primaryClass = {astro-ph.EP},
       adsurl = {https://ui.adsabs.harvard.edu/abs/2016ARA&A..54..441N}
}

@ARTICLE{Fabrycky2007,
       author = {{Fabrycky}, Daniel and {Tremaine}, Scott},
        title = "{Shrinking Binary and Planetary Orbits by Kozai Cycles with Tidal Friction}",
      journal = {\apj},
         year = 2007,
        month = nov,
       volume = {669},
       number = {2},
        pages = {1298-1315},
          doi = {10.1086/521702},
archivePrefix = {arXiv},
       eprint = {0705.4285},
 primaryClass = {astro-ph},
       adsurl = {https://ui.adsabs.harvard.edu/abs/2007ApJ...669.1298F}
}

@ARTICLE{Dawson2018,
       author = {{Dawson}, Rebekah I. and {Johnson}, John Asher},
        title = "{Origins of Hot Jupiters}",
      journal = {\araa},
         year = 2018,
        month = sep,
       volume = {56},
        pages = {175-221},
          doi = {10.1146/annurev-astro-081817-051853},
archivePrefix = {arXiv},
       eprint = {1801.06117},
 primaryClass = {astro-ph.EP},
       adsurl = {https://ui.adsabs.harvard.edu/abs/2018ARA&A..56..175D}
}

@ARTICLE{Esposito2026,
       author = {{Esposito}, Julia and {Li}, Gongjie and {Wang}, Songhu},
        title = "{Unified Formation Channel of Hot and Warm Jupiters via Planet─Planet Scattering}",
      journal = {\apjl},
         year = 2026,
        month = may,
       volume = {1003},
       number = {1},
          eid = {L3},
        pages = {L3},
          doi = {10.3847/2041-8213/ae61b0},
archivePrefix = {arXiv},
       eprint = {2603.22409},
 primaryClass = {astro-ph.EP},
       adsurl = {https://ui.adsabs.harvard.edu/abs/2026ApJ..1003L...3E}
}

@ARTICLE{Wang2024,
       author = {{Wang}, Xian-Yu and {Rice}, Malena and {Wang}, Songhu and {Kanodia}, Shubham and {Dai}, Fei and {Logsdon}, Sarah E. and {Schweiker}, Heidi and {Teske}, Johanna K. and {Butler}, R. Paul and {Crane}, Jeffrey D. and {Shectman}, Stephen and {Quinn}, Samuel N. and {Kostov}, Veselin and {Osborn}, Hugh P. and {Goeke}, Robert F. and {Eastman}, Jason D. and {Shporer}, Avi and {Rapetti}, David and {Collins}, Karen A. and {Watkins}, Cristilyn N. and {Relles}, Howard M. and {Ricker}, George R. and {Seager}, Sara and {Winn}, Joshua N. and {Jenkins}, Jon M.},
        title = "{Single-star Warm-Jupiter Systems Tend to Be Aligned, Even around Hot Stellar Hosts: No T $_{eff}$-{\ensuremath{\lambda}} Dependency}",
      journal = {\apjl},
         year = 2024,
        month = sep,
       volume = {973},
       number = {1},
          eid = {L21},
        pages = {L21},
          doi = {10.3847/2041-8213/ad7469},
archivePrefix = {arXiv},
       eprint = {2408.10038},
 primaryClass = {astro-ph.EP},
       adsurl = {https://ui.adsabs.harvard.edu/abs/2024ApJ...973L..21W}
}

@ARTICLE{EspinozaRetamal2025,
       author = {{Espinoza-Retamal}, Juan I. and {Jord{\'a}n}, Andr{\'e}s and {Brahm}, Rafael and {Petrovich}, Cristobal and {Sedaghati}, Elyar and {Stef{\'a}nsson}, Gu{\dh}mundur and {Hobson}, Melissa J. and {Tala Pinto}, Marcelo and {Mu{\~n}oz}, Diego J. and {Boyle}, Gavin and {Leiva}, Rodrigo and {Suc}, Vincent},
        title = "{The Spin─Orbit Alignment of Eight Warm Gas Giant Systems}",
      journal = {\aj},
         year = 2025,
        month = aug,
       volume = {170},
       number = {2},
          eid = {70},
        pages = {70},
          doi = {10.3847/1538-3881/ade22e},
archivePrefix = {arXiv},
       eprint = {2412.08692},
 primaryClass = {astro-ph.EP},
       adsurl = {https://ui.adsabs.harvard.edu/abs/2025AJ....170...70E}
}

@ARTICLE{Bowler2023,
       author = {{Bowler}, Brendan P. and {Tran}, Quang H. and {Zhang}, Zhoujian and {Morgan}, Marvin and {Ashok}, Katelyn B. and {Blunt}, Sarah and {Bryan}, Marta L. and {Evans}, Analis E. and {Franson}, Kyle and {Huber}, Daniel and {Nagpal}, Vighnesh and {Wu}, Ya-Lin and {Zhou}, Yifan},
        title = "{Rotation Periods, Inclinations, and Obliquities of Cool Stars Hosting Directly Imaged Substellar Companions: Spin-Orbit Misalignments Are Common}",
      journal = {\aj},
         year = 2023,
        month = apr,
       volume = {165},
       number = {4},
          eid = {164},
        pages = {164},
          doi = {10.3847/1538-3881/acbd34},
archivePrefix = {arXiv},
       eprint = {2301.04692},
 primaryClass = {astro-ph.EP},
       adsurl = {https://ui.adsabs.harvard.edu/abs/2023AJ....165..164B}
}

@ARTICLE{Benedict2022,
       author = {{Benedict}, G.~F. and {McArthur}, B.~E. and {Nelan}, E.~P. and {Wittenmyer}, R. and {Barnes}, R. and {Smotherman}, H. and {Horner}, J.},
        title = "{The {\ensuremath{\mu}} Arae Planetary System: Radial Velocities and Astrometry}",
      journal = {\aj},
         year = 2022,
        month = jun,
       volume = {163},
       number = {6},
          eid = {295},
        pages = {295},
          doi = {10.3847/1538-3881/ac6ac8},
archivePrefix = {arXiv},
       eprint = {2204.13706},
 primaryClass = {astro-ph.EP},
       adsurl = {https://ui.adsabs.harvard.edu/abs/2022AJ....163..295B}
}

@ARTICLE{McArthur2010,
       author = {{McArthur}, Barbara E. and {Benedict}, G. Fritz and {Barnes}, Rory and {Martioli}, Eder and {Korzennik}, Sylvain and {Nelan}, Ed and {Butler}, R. Paul},
        title = "{New Observational Constraints on the {\ensuremath{\upsilon}} Andromedae System with Data from the Hubble Space Telescope and Hobby-Eberly Telescope}",
      journal = {\apj},
         year = 2010,
        month = jun,
       volume = {715},
       number = {2},
        pages = {1203-1220},
          doi = {10.1088/0004-637X/715/2/1203},
       adsurl = {https://ui.adsabs.harvard.edu/abs/2010ApJ...715.1203M}
}

@Article{numpy,
 title         = {Array programming with {NumPy}},
 author        = {Charles R. Harris and K. Jarrod Millman and St{\'{e}}fan J.
                 van der Walt and Ralf Gommers and Pauli Virtanen and David
                 Cournapeau and Eric Wieser and Julian Taylor and Sebastian
                 Berg and Nathaniel J. Smith and Robert Kern and Matti Picus
                 and Stephan Hoyer and Marten H. van Kerkwijk and Matthew
                 Brett and Allan Haldane and Jaime Fern{\'{a}}ndez del
                 R{\'{i}}o and Mark Wiebe and Pearu Peterson and Pierre
                 G{\'{e}}rard-Marchant and Kevin Sheppard and Tyler Reddy and
                 Warren Weckesser and Hameer Abbasi and Christoph Gohlke and
                 Travis E. Oliphant},
 year          = {2020},
 month         = sep,
 journal       = {Nature},
 volume        = {585},
 number        = {7825},
 pages         = {357--362},
 doi           = {10.1038/s41586-020-2649-2},
 publisher     = {Springer Science and Business Media {LLC}},
 url           = {https://doi.org/10.1038/s41586-020-2649-2}
}

@software{pandas,
    author       = {The pandas development team},
    title        = {pandas-dev/pandas: Pandas},
    month        = feb,
    year         = 2020,
    publisher    = {Zenodo},
    version      = {latest},
    doi          = {10.5281/zenodo.3509134},
    url          = {https://doi.org/10.5281/zenodo.3509134}
}

@ARTICLE{scipy,
  author  = {Virtanen, Pauli and Gommers, Ralf and Oliphant, Travis E. and
            Haberland, Matt and Reddy, Tyler and Cournapeau, David and
            Burovski, Evgeni and Peterson, Pearu and Weckesser, Warren and
            Bright, Jonathan and {van der Walt}, St{\'e}fan J. and
            Brett, Matthew and Wilson, Joshua and Millman, K. Jarrod and
            Mayorov, Nikolay and Nelson, Andrew R. J. and Jones, Eric and
            Kern, Robert and Larson, Eric and Carey, C J and
            Polat, {\.I}lhan and Feng, Yu and Moore, Eric W. and
            {VanderPlas}, Jake and Laxalde, Denis and Perktold, Josef and
            Cimrman, Robert and Henriksen, Ian and Quintero, E. A. and
            Harris, Charles R. and Archibald, Anne M. and
            Ribeiro, Ant{\^o}nio H. and Pedregosa, Fabian and
            {van Mulbregt}, Paul and {SciPy 1.0 Contributors}},
  title   = {{{SciPy} 1.0: Fundamental Algorithms for Scientific
            Computing in Python}},
  journal = {Nature Methods},
  year    = {2020},
  volume  = {17},
  pages   = {261--272},
  adsurl  = {https://rdcu.be/b08Wh},
  doi     = {10.1038/s41592-019-0686-2},
}

@Article{matplotlib,
  Author    = {Hunter, J. D.},
  Title     = {Matplotlib: A 2D graphics environment},
  Journal   = {Computing in Science \& Engineering},
  Volume    = {9},
  Number    = {3},
  Pages     = {90--95},
  publisher = {IEEE COMPUTER SOC},
  doi       = {10.1109/MCSE.2007.55},
  year      = 2007
}

@ARTICLE{astroquery,
   author = {{Ginsburg}, A. and {Sip{\H o}cz}, B.~M. and {Brasseur}, C.~E. and
	{Cowperthwaite}, P.~S. and {Craig}, M.~W. and {Deil}, C. and
	{Guillochon}, J. and {Guzman}, G. and {Liedtke}, S. and {Lian Lim}, P. and
	{Lockhart}, K.~E. and {Mommert}, M. and {Morris}, B.~M. and
	{Norman}, H. and {Parikh}, M. and {Persson}, M.~V. and {Robitaille}, T.~P. and
	{Segovia}, J.-C. and {Singer}, L.~P. and {Tollerud}, E.~J. and
	{de Val-Borro}, M. and {Valtchanov}, I. and {Woillez}, J. and
	{The Astroquery collaboration} and {a subset of the astropy collaboration}
	},
    title = "{astroquery: An Astronomical Web-querying Package in Python}",
  journal = {\aj},
archivePrefix = "arXiv",
   eprint = {1901.04520},
 primaryClass = "astro-ph.IM",
     year = 2019,
    month = mar,
   volume = 157,
      eid = {98},
    pages = {98},
      doi = {10.3847/1538-3881/aafc33},
   adsurl = {https://adsabs.harvard.edu/abs/2019AJ....157...98G}
}

@article{astropy:2013,
        Adsurl = {https://adsabs.harvard.edu/abs/2013A%26A...558A..33A},
        Archiveprefix = {arXiv},
        Author = {{Astropy Collaboration} and {Robitaille}, T.~P. and {Tollerud}, E.~J. and {Greenfield}, P. and {Droettboom}, M. and {Bray}, E. and {Aldcroft}, T. and {Davis}, M. and {Ginsburg}, A. and {Price-Whelan}, A.~M. and {Kerzendorf}, W.~E. and {Conley}, A. and {Crighton}, N. and {Barbary}, K. and {Muna}, D. and {Ferguson}, H. and {Grollier}, F. and {Parikh}, M.~M. and {Nair}, P.~H. and {Unther}, H.~M. and {Deil}, C. and {Woillez}, J. and {Conseil}, S. and {Kramer}, R. and {Turner}, J.~E.~H. and {Singer}, L. and {Fox}, R. and {Weaver}, B.~A. and {Zabalza}, V. and {Edwards}, Z.~I. and {Azalee Bostroem}, K. and {Burke}, D.~J. and {Casey}, A.~R. and {Crawford}, S.~M. and {Dencheva}, N. and {Ely}, J. and {Jenness}, T. and {Labrie}, K. and {Lim}, P.~L. and {Pierfederici}, F. and {Pontzen}, A. and {Ptak}, A. and {Refsdal}, B. and {Servillat}, M. and {Streicher}, O.},
        Doi = {10.1051/0004-6361/201322068},
        Eid = {A33},
        Eprint = {1307.6212},
        Journal = {\aap},
        Month = oct,
        Pages = {A33},
        Primaryclass = {astro-ph.IM},
        Title = {{Astropy: A community Python package for astronomy}},
        Volume = 558,
        Year = 2013}

@ARTICLE{astropy:2018,
               author = {{Astropy Collaboration} and {Price-Whelan}, A.~M. and
                 {Sip{\H{o}}cz}, B.~M. and {G{\"u}nther}, H.~M. and {Lim}, P.~L. and
                 {Crawford}, S.~M. and {Conseil}, S. and {Shupe}, D.~L. and
                 {Craig}, M.~W. and {Dencheva}, N. and {Ginsburg}, A. and {Vand
                erPlas}, J.~T. and {Bradley}, L.~D. and {P{\'e}rez-Su{\'a}rez}, D. and
                 {de Val-Borro}, M. and {Aldcroft}, T.~L. and {Cruz}, K.~L. and
                 {Robitaille}, T.~P. and {Tollerud}, E.~J. and {Ardelean}, C. and
                 {Babej}, T. and {Bach}, Y.~P. and {Bachetti}, M. and {Bakanov}, A.~V. and
                 {Bamford}, S.~P. and {Barentsen}, G. and {Barmby}, P. and
                 {Baumbach}, A. and {Berry}, K.~L. and {Biscani}, F. and {Boquien}, M. and
                 {Bostroem}, K.~A. and {Bouma}, L.~G. and {Brammer}, G.~B. and
                 {Bray}, E.~M. and {Breytenbach}, H. and {Buddelmeijer}, H. and
                 {Burke}, D.~J. and {Calderone}, G. and {Cano Rodr{\'\i}guez}, J.~L. and
                 {Cara}, M. and {Cardoso}, J.~V.~M. and {Cheedella}, S. and {Copin}, Y. and
                 {Corrales}, L. and {Crichton}, D. and {D'Avella}, D. and {Deil}, C. and
                 {Depagne}, {\'E}. and {Dietrich}, J.~P. and {Donath}, A. and
                 {Droettboom}, M. and {Earl}, N. and {Erben}, T. and {Fabbro}, S. and
                 {Ferreira}, L.~A. and {Finethy}, T. and {Fox}, R.~T. and
                 {Garrison}, L.~H. and {Gibbons}, S.~L.~J. and {Goldstein}, D.~A. and
                 {Gommers}, R. and {Greco}, J.~P. and {Greenfield}, P. and
                 {Groener}, A.~M. and {Grollier}, F. and {Hagen}, A. and {Hirst}, P. and
                 {Homeier}, D. and {Horton}, A.~J. and {Hosseinzadeh}, G. and {Hu}, L. and
                 {Hunkeler}, J.~S. and {Ivezi{\'c}}, {\v{Z}}. and {Jain}, A. and
                 {Jenness}, T. and {Kanarek}, G. and {Kendrew}, S. and {Kern}, N.~S. and
                 {Kerzendorf}, W.~E. and {Khvalko}, A. and {King}, J. and {Kirkby}, D. and
                 {Kulkarni}, A.~M. and {Kumar}, A. and {Lee}, A. and {Lenz}, D. and
                 {Littlefair}, S.~P. and {Ma}, Z. and {Macleod}, D.~M. and
                 {Mastropietro}, M. and {McCully}, C. and {Montagnac}, S. and
                 {Morris}, B.~M. and {Mueller}, M. and {Mumford}, S.~J. and {Muna}, D. and
                 {Murphy}, N.~A. and {Nelson}, S. and {Nguyen}, G.~H. and
                 {Ninan}, J.~P. and {N{\"o}the}, M. and {Ogaz}, S. and {Oh}, S. and
                 {Parejko}, J.~K. and {Parley}, N. and {Pascual}, S. and {Patil}, R. and
                 {Patil}, A.~A. and {Plunkett}, A.~L. and {Prochaska}, J.~X. and
                 {Rastogi}, T. and {Reddy Janga}, V. and {Sabater}, J. and
                 {Sakurikar}, P. and {Seifert}, M. and {Sherbert}, L.~E. and
                 {Sherwood-Taylor}, H. and {Shih}, A.~Y. and {Sick}, J. and
                 {Silbiger}, M.~T. and {Singanamalla}, S. and {Singer}, L.~P. and
                 {Sladen}, P.~H. and {Sooley}, K.~A. and {Sornarajah}, S. and
                 {Streicher}, O. and {Teuben}, P. and {Thomas}, S.~W. and
                 {Tremblay}, G.~R. and {Turner}, J.~E.~H. and {Terr{\'o}n}, V. and
                 {van Kerkwijk}, M.~H. and {de la Vega}, A. and {Watkins}, L.~L. and
                 {Weaver}, B.~A. and {Whitmore}, J.~B. and {Woillez}, J. and
                 {Zabalza}, V. and {Astropy Contributors}},
                title = "{The Astropy Project: Building an Open-science Project and Status of the v2.0 Core Package}",
              journal = {\aj},
                 year = 2018,
                month = sep,
               volume = {156},
               number = {3},
                  eid = {123},
                pages = {123},
                  doi = {10.3847/1538-3881/aabc4f},
        archivePrefix = {arXiv},
               eprint = {1801.02634},
         primaryClass = {astro-ph.IM},
               adsurl = {https://ui.adsabs.harvard.edu/abs/2018AJ....156..123A}
        }

@ARTICLE{Nelson2016,
       author = {{Nelson}, Benjamin E. and {Robertson}, Paul M. and {Payne}, Matthew J. and {Pritchard}, Seth M. and {Deck}, Katherine M. and {Ford}, Eric B. and {Wright}, Jason T. and {Isaacson}, Howard T.},
        title = "{An empirically derived three-dimensional Laplace resonance in the Gliese 876 planetary system}",
      journal = {\mnras},
         year = 2016,
        month = jan,
       volume = {455},
       number = {3},
        pages = {2484-2499},
          doi = {10.1093/mnras/stv2367},
archivePrefix = {arXiv},
       eprint = {1504.07995},
 primaryClass = {astro-ph.EP},
       adsurl = {https://ui.adsabs.harvard.edu/abs/2016MNRAS.455.2484N}
}
\bibliographystyle{aasjournalv7}

\end{document}